\documentclass{aastex7}
\usepackage{amsmath,amssymb}
\usepackage{mathtools}
\usepackage{graphicx}
\usepackage{epstopdf}
 \usepackage{amssymb}
\usepackage{comment}
\usepackage{amsmath}
\usepackage{subcaption}
\usepackage{placeins}
\usepackage{tikz}
\usetikzlibrary{arrows.meta}
\usepackage{xcolor}
 \usepackage{hyperref}

\newcommand{\bu}{\mathbf{u}}

\newcommand{\bx}{\mathbf{x}}

\newcommand{\D}{\partial}

\renewcommand{\bv}[1]{\boldsymbol{#1}}

\newcommand{\uvec}{\bv{u}}

\submitjournal{ApJ}

\shorttitle{Self-sustaining MHD Keplerian turbulence}
\shortauthors{Kim, Farrell \& Bhattacharjee}

\begin{document}

\title{A self-sustaining mechanism in magnetohydrodynamic Keplerian turbulence revealed by statistical state dynamics}

\author[gname='Eojin',sname='Kim']{Eojin Kim}
\affiliation{Department of Astrophysical Sciences, Princeton University, Princeton, NJ 08544, USA}
\email[show]{eojin.kim@princeton.edu}

\author[gname=Brian, sname=Farrell]{Brian F. Farrell}
\affiliation{Department of Earth and Planetary Sciences, Harvard University, Cambridge, MA 02139, USA}
\email{farrell@seas.harvard.edu}

\author[gname=Amitava, sname=Bhattacharjee]{Amitava Bhattacharjee}
\affiliation{Department of Astrophysical Sciences, Princeton University, Princeton, NJ 08544, USA}
\email{amitava@princeton.edu}

\begin{abstract}
Accretion disks require outward transport of angular momentum, yet Keplerian flow is hydrodynamically stable and is also stable to the magnetorotational instability (MRI) in the absence of an imposed mean magnetic field. 
How disk turbulence and angular momentum transport are sustained without an imposed field therefore remains an open question. Similarly, most wall-bounded shear flows are linearly stable, yet it has been shown that, in the statistical state dynamics (SSD) formulation of the stability problem for these flows, a roll-streak structure (RSS) instability arises in the presence of a weak background field of turbulence. This instability can result in transition to a strongly turbulent state maintained by a self-sustaining process (SSP). To determine whether a similar dynamics operates in the Keplerian shearing box model with no imposed mean field, we formulate incompressible MHD as an SSD closed at second order. We show that a channel solution instability arises in the presence of a weak incoherent background of velocity and magnetic fluctuations at the approximate level of 7\% of the vertical field needed for the MRI at the same Reynolds number. In the presence of small background turbulence, this instability equilibrates to a fixed point of SSD and, at larger excitation, to chaotic turbulent states. Once transition to turbulence occurs, the stochastic excitation can be removed and the turbulence self-sustains. In both the fixed point and the turbulent states, the turbulence is associated with angular momentum transport and large-scale coherent dynamos. These predictions are verified in the associated direct numerical simulations.
\end{abstract}

\section{Introduction}\label{sec:intro}
Accretion disks are found around young stars, in interacting binaries, and around the supermassive black holes that power active galactic nuclei. In each case, material transport into the central object requires the disk transport angular momentum outward. In the widely used $\alpha$-disk model, the required turbulent stresses are parameterized as an effective viscosity proportional to the local pressure \citep{Shakura-Sunyaev-1973}. However, this parameterization leaves open the central physical question: what produces and sustains the turbulence?
This question is not easily answered because the angular momentum of a Keplerian disk increases outward, so that the disk is hydrodynamically stable by  Rayleigh's criterion and, in the absence of a magnetic field, has no linear instability. However, in a conducting disk with an imposed mean magnetic field,  the magnetorotational instability (MRI) destabilizes the Keplerian flow and can transport angular momentum outward \citep{Balbus 1991a, Balbus 1991b}. Subsequent investigations have examined both nonzero-net-flux and zero-net-flux configurations of the MRI \citep{Hawley-Gammie-Balbus-1995}. While the MRI has become the standard explanation for angular-momentum transport in ionized disks \citep{Balbus-Hawley-1998}, in both nonzero-net-flux and zero-net-flux cases it relies on an imposed background mean magnetic field.  Moreover, studies have shown that, despite being linearly stable, conducting Keplerian flow without an imposed mean magnetic field can support a turbulent self-sustaining state.  This turbulence has been attributed to a subcritical nonlinear instability \citep{Rincon-Ogilvie-Proctor-2007, Riols-etal-2013}.  While the consequences of this instability in the context of nonlinear dynamics and chaos theory have been explored in depth, the specific mechanism underlying this nonlinear instability sustaining disk turbulence and angular-momentum transport in Keplerian flow without an imposed equilibrium magnetic field remains an open question.

In common with disk turbulence,  most wall-bounded shear flows are also linearly stable. Nevertheless, streamwise roll-streak structures (RSS) producing strong momentum transport are ubiquitous in wall-turbulence \citep{Kline 1962, Smith 1983}. Although most laminar wall-bounded shear flows are linearly stable, the RSS in these flows is known to be unstable in the presence of weak background turbulence.
This instability arises by a mechanism in which Reynolds stresses associated with an unstructured background field of turbulence are systematically organized by a perturbation RSS streak to force roll structures that maintain the lift-up mechanism underlying the feedback process of the modal instability \citep{Farrell-Ioannou-2012, Farrell-Ioannou-2016-bifur}. This instability underlying RSS formation in wall-turbulence is not an instability in the state space of the primitive variables but an instability of the statistical state dynamics (SSD), in which the state space is that of the cumulants characterizing the turbulence. The SSD instability typically equilibrates to either fixed-point or turbulent states, including self-sustaining turbulence \citep{Farrell-Ioannou-2012}. 

 Previously, the MHD equations have been formulated in SSD form to investigate the MRI dynamo \citep{Squire-Bhattacharjee-2015}. Recently, \citet{Kim CouetteMHD} showed that  nonlinear SSD instabilities, finite-amplitude equilibria, and self-sustaining turbulent dynamos are supported in conducting Couette flow by the SSD MHD equations. Success in finding SSD instability and associated nonlinear equilibria, including self-sustaining turbulent states, in Couette MHD systems suggests applying SSD to Keplerian flow with zero imposed mean magnetic field. 

In this work we show that a velocity and magnetic field composite RSS is destabilized in the SSD of Keplerian flow in the absence of an imposed mean magnetic field.  The SSD equations used are the MHD equations closed at second order.  Both the MHD RSS instabilities and their nonlinear equilibria exhibit large-scale dynamo action and angular momentum transport.
Nonlinear equilibration of these SSD instabilities leads to either a fixed point or a turbulent regime. Importantly, once transition to turbulence occurs, the small-scale turbulence maintenance parameterization required for RSS instability in the SSD  can be removed, after which the turbulence sustains itself.

\section{Governing equations and boundary conditions}\label{sec:pimhd}

We study the dynamics of a turbulent, incompressible, electrically conducting Keplerian flow in the absence of a background magnetic field, using a coordinate system $(x,y,z)$ aligned with the streamwise (azimuthal), spanwise (negative radial), and vertical directions, respectively. The governing equations are:\\ 

\begin{equation}
 \left( \frac{\D}{\D t} + \uvec \cdot \nabla\right) \uvec = -\frac{1}{\rho_o}\nabla p -\nabla \Phi_t-2 \Omega_o \hat{z}\times \bv{u}+\frac{1}{4 \pi \rho_o \mu_o}(\bv{B} \cdot \nabla)\bv{B} + \nu \Delta \uvec 
\end{equation}

\begin{equation}
\frac{\partial \bv{B}}{\partial t}+ (\bv{u} \cdot \nabla) \bv{B}= (\bv{B} \cdot \nabla) \bv{u} + \eta \Delta \bv{B}
\end{equation}
\begin{equation}
\nabla\cdot\bv{u}=0, \qquad \nabla\cdot\bv{B}=0,
\label{divfree}
\end{equation}
in which appear the fluid density, $\rho_0$, the tidal potential,$\Phi_t$, the kinematic viscosity, $\nu$, and the magnetic diffusivity,
$\eta=\frac{1}{\mu_o \sigma}$ with $\mu_0$ the permeability and $\sigma$ the conductivity.
Keplerian shearing box flow is assumed with distance
nondimensionalized by the half cross-stream channel width, L,  and characteristic velocity $U=\Omega_o L$. The dimensionless equations are:

\begin{equation}
 \left( \frac{\D}{\D t} + \uvec \cdot \nabla\right) \uvec = -\nabla p +2qy \hat{y}-z \hat{z}-2 \hat{z} \times \bv{u}+(\bv{B} \cdot \nabla)\bv{B} + \frac{1}{Re} \Delta \uvec 
\label{dimlessmomeq}
\end{equation}

\begin{equation}
\frac{\partial \bv{B}}{\partial t}+ (\bv{u} \cdot \nabla) \bv{B}= (\bv{B} \cdot \nabla) \bv{u} + \frac{1}{Re_{m}}\Delta \bv{B}
\label{dimlessinductioneq}
\end{equation}\\
in which $q\equiv-\,d\ln\Omega/d\ln r$ is the dimensionless shear rate of the disk at the reference radius $r_o$, about which
the shearing box is centred and which rotates with angular velocity $\Omega_o$. For Keplerian rotation,
$\Omega\propto r^{-3/2}$, so that $q=\frac{3}{2}$. The term $2qy\,\hat{y}$ is the tidal acceleration, the
residual of the centrifugal and gravitational accelerations expanded about $r_o$, and $-z\,\hat{z}$ is the vertical component of
gravity.
The Reynolds number, $Re$, and magnetic Reynolds number,  $Re_m$, are defined in terms of the kinematic viscosity, $\nu$, and the magnetic diffusivity, $\eta$: 
\begin{equation}
Re=\frac{U L}{\nu}= \frac{\Omega_o L^2}{\nu}, ~~Re_m=\frac{U L}{\eta}=\frac{\Omega_o L^2}{\eta}.
\end{equation}

Periodic boundary conditions are imposed in the streamwise (azimuthal) and spanwise (vertical) directions and  shearing periodic boundary conditions are applied in y (negative radial) direction 
\begin{equation} \bv{u}(x,y,z)=\bv{u}(x\pm 2qt,y\pm 2,z)\mp 2q \hat{x}
\end{equation}
\begin{equation} \bv{B}(x,y,z)=\bv{B}(x\pm 2qt,y\pm 2,z)
\end{equation}\\
With these boundary conditions, equations \eqref{dimlessmomeq} and \eqref{dimlessinductioneq} permit equilibrium solutions of the form:
\begin{equation}
\bv{u}_e=\frac{3}{2}y\hat{i}
\label{ue}
\end{equation}
\begin{equation}
\bv{B}_e=B_o \hat{k}
\label{Be}
\end{equation}
The velocity equilibrium \eqref{ue} is the linear shear flow $q y\,\hat{x}$, which is the Keplerian velocity profile seen in
the frame co-rotating with $r_o$. In this rotating frame the tidal acceleration, $2qy\,\hat{y}$, is balanced by the
Coriolis force acting on this shear flow, $-2\hat{z}\times\bv{u}_e=-2qy\,\hat{y}$.
\section{Formulation of the SSD for Keplerian MHD turbulence}
Our focus is on studying composite velocity-magnetic field RSS dynamics using the MHD equations in SSD form.  The choice of Reynolds average is crucial in constructing an SSD that represents the underlying physics in the most transparent manner.  We choose the streamwise (x) average for our Reynolds average.  An average in an independent variable is indicated with square brackets, so e.g. the x average is $[]_x$.   An overbar is used to denote an average in x so that:\\
\begin{equation}
\overline{\bv{u}}=[\bv{u}]_x=\overline{u}_x(y,z,t) \hat{i}+ \overline{u}_y(y,z,t) \hat{j}+\overline{u}_z(y,z,t) \hat{k}
\end{equation}
\begin{equation}
\overline{\bv{B}}=[\bv{B}]_x=\overline{B}_x(y,z,t) \hat{i}+ \overline{B}_y(y,z,t) \hat{j}+\overline{B}_z(y,z,t) \hat{k}.
\end{equation}\\

We decompose state variables into streamwise mean and fluctuations:\\

\begin{equation}
\bv{u}(x,y,z,t)=\bv{\overline{u}}(y,z,t)+\bv{u'}(x,y,z,t)
\end{equation}
\begin{equation}
\bv{B}(x,y,z,t)=\overline{\bv{B}}(y,z,t)+\bv{B'}(x,y,z,t).
\end{equation}\\ 

The equations for the streamwise means are:\\

\begin{equation}
\frac{\partial \bv{\overline{u}}}{\partial t}=-(\bv{\overline{u}}\cdot \nabla)\bv{\overline{u}} - \overline{\bv{u'}\cdot \nabla \bv{u'}}   -\nabla \overline{p} +2qy \hat{y}-z \hat{z}-2 \hat{z} \times \bv{\overline{u}} +(\bv{\overline{B}} \cdot \nabla)\bv{\overline{B}} + \overline{(\bv{B'}\cdot \nabla)\bv{B'}} + \frac{1}{Re} \Delta \bv{\overline{u}}
\end{equation}
\begin{equation}
\frac{\partial \overline{\bv{B}}}{\partial t}= -(\overline{\bv{u}}\cdot \nabla)\overline{\bv{B}}+ (\overline{\bv{B}}\cdot \nabla) \overline{\bv{u}}- \overline{(\bv{u'}\cdot \nabla)\bv{B'}}+ (\overline{\bv{B'}\cdot \nabla)\bv{u'}}+\frac{1
}{Re_{m}} \Delta\overline{\bv{B}}.
\end{equation}\\

The fluctuation equations result from subtracting the mean equations from the full equations:\\

\begin{equation}
\frac{\partial \bv{u'}}{\partial t}=- (\bv{\overline{u}}\cdot \nabla)\bv{u'}- (\bv{u'}\cdot \nabla)\bv{\overline{u}}-\nabla p'-2 \hat{z} \times \bv{u}'+ (\overline{\bv{B}}\cdot \nabla)\bv{B'}+ (\bv{B'}\cdot \nabla)\overline{\bv{B}}+ \frac{1}{Re} \Delta \bv{u'}+\epsilon^{1/2} \bv{F_{u'}}\bv{\xi(t)}
\label{uprimeequation}
\end{equation}
\begin{equation}
\frac{\partial \bv{B'}}{\partial t}=-(\overline{\bv{u}}\cdot \nabla)\bv{B'}-(\bv{u'}\cdot \nabla) \overline{\bv{B}}+(\overline{\bv{B}}\cdot \nabla) \bv{u'}+ (\bv{B'}\cdot \nabla)\overline{\bv{u}}+\frac{1}{Re_{m}} \Delta \bv{B'}+ \epsilon^{1/2} \bv{F_{B'}}\bv{\chi(t)}
\label{Bprimeequation}
\end{equation}\\
in which a stochastic parameterization formed by the fluctuation structure matrices $\bv{F_{u'}},\bv{F_{B'}}$ and vectors of independent temporally delta-correlated stochastic processes $\bv{\xi(t)},\bv{\chi(t)}$ replaces the non-linear fluctuation-fluctuation interaction terms in the momentum and induction equations \eqref{uprimeequation}, \eqref{Bprimeequation}. These stochastic terms also serve to parameterize any exogenous excitation in the model.  Note that with this  parameterization for the nonlinear terms in the fluctuation equations, the fluctuation equations become linear and the resulting overall dynamics is quasi-linear.\\
Equations \eqref{uprimeequation}, \eqref{Bprimeequation} can be rewritten as
\begin{equation}
\frac{\partial \bv{u'}}{\partial t}=\mathbf{A}_{\mathbf{u'u'}}(\overline{\mathbf u})\mathbf{u'}+\mathbf{A}_{\mathbf{u'B'}}(\overline{\mathbf B})\mathbf B'+ \epsilon^{1/2}\mathbf{F}_{\mathbf u'} \mathbf{\xi} (t)
\label{uprimeeqintermsofindividualA}
\end{equation}
\begin{equation}
\frac{\partial \bv{B'}}{\partial t}=\mathbf{A}_{\mathbf{B'u'}}(\overline{\mathbf B})\mathbf{u'}+\mathbf{A}_{\mathbf{B'B'}}(\overline{\mathbf u})\mathbf B'+ \epsilon^{1/2}\mathbf{F}_{\mathbf B'} \mathbf{\chi} (t)
\label{BprimeeqintermsofindividualA}
\end{equation}

We define the mean state variable as\\
\begin{equation}
\bv{\Gamma}=[\bv{\overline{u}}, \overline{\bv{B}}]^{T}.
\end{equation}\\
The mean equation can be written as:\\ 

\begin{equation}
\begin{aligned}
\begin{split}
\frac{\partial \bv{\Gamma}}{\partial t}=\begin{bmatrix}-(\bv{\overline{u}}\cdot \nabla)\bv{\overline{u}}-\nabla \overline{p}+2qy \hat{y}-z \hat{z}-2 \hat{z} \times \bv{\overline{u}}+ (\overline{\bv{B}}\cdot \nabla )\overline{\bv{B}}+\frac{1}{Re}\Delta \bv{\overline{u}} \\ -(\overline{\bv{u}}\cdot \nabla)\overline{\bv{B}}+ (\overline{\bv{B}}\cdot \nabla) \overline{\bv{u}}+\frac{1}{Re_{\eta}}\Delta\overline{\bv{B}}
\end{bmatrix}\\+\begin{bmatrix} -(\overline{\bv{u'}\cdot \nabla) \bv{u
'}}+ \overline{(\bv{B'}\cdot \nabla)\bv{B'}} \\ - \overline{(\bv{u'}\cdot \nabla)\bv{B'}}+ (\overline{\bv{B'}\cdot \nabla)\bv{u'}}
\end{bmatrix}
\end{split}
\end{aligned}
\end{equation}\\

An ensemble average is denoted by angle brackets $<>$.  To formulate our SSD, an equation for the infinite ensemble average fluctuation covariance 

\begin{equation}
\mathbf{C}(\bx_1,\bx_2) \equiv
\left\langle
\begin{matrix}
  \bu'(\bx_1) \otimes \bu'(\bx_2) & \bu'(\bx_1) \otimes \mathbf{B}'(\bx_2) \\[4pt]
  \mathbf{B}'(\bx_1) \otimes \bu'(\bx_2) & \mathbf{B}'(\bx_1) \otimes \mathbf{B}'(\bx_2)
\end{matrix}
\right\rangle
\end{equation}
is used.  In light of our choice of the x average for our Reynolds average substituting the ensemble average for the x average relies on invoking the ergodic hypothesis.  The reason for choosing the ensemble average to calculate x average quantities is that
under the assumption that the stochastic closure is white in time, an evolution equation for the infinite ensemble average covariance of the fluctuation state
can be directly obtained in the form of the time-dependent Lyapunov equation \citep{Farrell 2019}:  

\begin{equation}
\partial_t \bv{C}=\bv{A}(\bv{\Gamma}) \bv{C} +\bv{C} \bv{A}(\bv{\Gamma})^{\dagger}+ \epsilon\bv{Q}
\end{equation}\\
in which $\bv{A}$ is obtained from  collecting linear operators from the fluctuation equations \eqref{uprimeeqintermsofindividualA} and  \eqref{BprimeeqintermsofindividualA}\\
\begin{equation}
\bv{A}\equiv \begin{bmatrix}\bv{A}_{\bv{u'u'}}(\overline{\mathbf u}) && \bv{A}_{\bv{u'B'}}(\overline{\mathbf B}) \\\bv{A}_{\bv{B'u'}}(\overline{\mathbf B}) && \bv{A}_{\bv{B'B'}}(\overline{\mathbf u})\end{bmatrix}
\end{equation}
and the stochastic closure, whose amplitude is set by the excitation parameter $\epsilon$, is\\
\begin{equation} 
 \bv{Q}= \begin{bmatrix}\bv{Q}_{\bv{u'}\bv{u'}} && \bv Q_{\bv {u'B'}} \\ \bv Q_{\bv {B'u'}} &&\bv{Q}_{\bv{B'}\bv{B'}}
 \end{bmatrix}
\end{equation}\\
in which the fluctuation excitation structure correlation matrices appear: 
\begin{equation}
\bv{Q_{u'u'}}=\bv{F_{u'}}\bv{F_{u'}}^{\dagger}
\end{equation}
\begin{equation}
\bv{Q_{B'B'}}=\bv{F_{B'}}\bv{F_{B'}}^{\dagger}.
\end{equation}
\begin{equation}
\bv{Q}_{\bv{u'B'}}=\bv{F}_{\bv{u}'}\bv{F}_{\bv{B}'}^{\dagger}
\end{equation}\\
$\bv{Q}_{\bv{B'u'}}=\bv{Q}_{\bv{u'B'}}^{\dagger}$ is required.

The spatial covariance of the excitation structures, $\bv{Q}_{\bv{u'B'}},\bv{Q}_{\bv{u'u'}}$ and $\bv{Q}_{\bv{B'B'}}$, are chosen to excite each degree of
freedom equally in space, which is accomplished by choosing them to be the identity. \\

We refer to this second order SSD as the S3T SSD \citep{Farrell-Ioannou-2019} and write it in compact form as:\\ 

\begin{equation}
\partial_t \bv{\Gamma}=\bv{G}(\bv{\Gamma})+\bv{L}_{\mathbf{\Gamma}}\bv{C}
\label{compositemeaneq}
\end{equation}
\begin{equation}
\partial_t \bv{C}=\bv{A}(\bv{\Gamma}) \bv{C} +\bv{C} \bv{A}(\bv{\Gamma})^{\dagger}+ \epsilon\bv{Q}
\label{compositecovarianceeq}
\end{equation}\\

where\\

\begin{equation}
\bv{G}(\bv{\Gamma})=\begin{bmatrix}-(\bv{\overline{u}}\cdot \nabla)\bv{\overline{u}}-\nabla \overline{p}+2qy \hat{y}-z \hat{z}-2 \hat{z} \times \bv{\overline{u}}+ (\overline{\bv{B}}\cdot \nabla )\overline{\bv{B}}+\frac{1}{Re}\Delta \bv{\overline{u}} \\ -(\overline{\bv{u}}\cdot \nabla)\overline{\bv{B}}+ (\overline{\bv{B}}\cdot \nabla) \overline{\bv{u}}+\frac{1}{Re_{m}}\Delta\overline{\bv{B}}
\end{bmatrix}
\end{equation}
\begin{equation}
\bv{L}_{\mathbf \Gamma}\bv{C}=\begin{bmatrix} -(\overline{\bv{u'}\cdot \nabla) \bv{u
'}}+ \overline{(\bv{B'}\cdot \nabla)\bv{B'}} \\ - \overline{(\bv{u'}\cdot \nabla)\bv{B'}}+ (\overline{\bv{B'}\cdot \nabla)\bv{u'}}
\end{bmatrix}.
\end{equation}

For the purpose of integration and to isolate as diagnostic variables the streamwise mean streamwise velocity and magnetic field components and the streamwise mean spanwise-cross stream velocity and magnetic field we take advantage of the velocity and magnetic fields being nondivergent to write the S3T SSD mean equations using as state variables for the streamwise mean state the streamwise component of velocity and of magnetic field and the cross-stream-spanwise components of velocity and magnetic field expressed using  streamfunctions
 as 
$\bv{\Gamma}=[\overline{u}_x, \Psi, \overline{B}_x, \Xi]^{T}$ with the mean velocity and magnetic field streamfunctions respectively defined as:

\begin{equation}
-\partial_z\Psi= \overline{u}_y, ~~\partial_y \Psi= \overline{u}_z
\end{equation}
\begin{equation}
-\partial_z\Xi= \overline{B}_y, ~~\partial_y \Xi= \overline{B}_z.
\end{equation}\\

The mean state dynamics exclusive of the fluctuation-fluctuation term are:\\ 

\begin{equation}
\bv{G}(\bv{\Gamma})=\begin{bmatrix} G_{\overline{u}_x}(\bv{\Gamma})\\ G_{\Psi}(\bv{\Gamma}) \\ G_{\overline{B}_x}(\bv{\Gamma}) \\ G_{\Xi}(\bv{\Gamma})
\end{bmatrix},\end{equation}\\
in which are defined separately the equations for the mean components of the velocity and magnetic field:\\

\begin{equation} G_{\overline{u}_x}(\bv{\Gamma})= \partial_y\overline{u}_x \partial_z \Psi -\partial_z \overline{u}_x\partial_y \Psi+\Delta_1 \frac{\overline{u}_x}{Re}-2 \partial_z \Psi-\partial_y \overline{B}_x \partial_z \Xi+\partial_z\overline{B}_x\partial_y\Xi \end{equation}
\begin{equation}
\begin{aligned}
\begin{split}
G_{\Psi}(\bv{\Gamma})= \Delta^{-1}[(\partial_{yy}-\partial_{zz})(\partial_y \Psi \partial_z \Psi-\partial_y\Xi\partial_z\Xi)-\partial_{yz}((\partial_y \Psi)^2-(\partial_z \Psi)^2-(\partial_y \Xi)^2+(\partial_z \Xi)^2)\\+\frac{1}{Re} \Delta \Delta \overline{\Psi}+ 2 \partial_z \overline{u}_x]
\end{split}
\end{aligned}
\end{equation}
\begin{equation}
G_{\overline{B}_x}(\bv{\Gamma})=
\frac{\partial (-\overline{u}_x\partial_z\Xi+\partial_z\Psi \overline{B}_x)}{\partial y}-\frac{\partial (\partial_y \Psi \overline{B}_x-\overline{u}_x \partial_y \Xi)}{\partial z}+\frac{1}{Re_{m}}\Delta \overline{B}_x
\end{equation}
\begin{equation}
G_{\Xi}(\bv{\Gamma})=
\Delta^{-1}[-(\partial_{yy}+\partial_{zz})(-\partial_{z}\Psi\partial_y \Xi+\partial_y \Psi \partial_z \Xi)+ \frac{1}{Re_m}\Delta \Delta \Xi]
\end{equation}\\

The fluctuation-fluctuation term in the mean equation is:\\

\begin{equation}
\bv{L}_{\mathbf \Gamma}\bv{C}=\begin{bmatrix}-\partial_y \overline{u_x'u_y'}-\partial_z \overline{u_x'u_z'}+\partial_y \overline{B_x'B_y'}+\partial_z \overline{B_x'B_z'} \\ \Delta^{-1} [(\partial_{yy}-\partial_{zz})(-\overline{u_y'u_z'}+\overline{B_y'B_z'})-\partial_{yz}(\overline{u_z'^2}-\overline{u_y'^2}- \overline{B'^2_z}+\overline{B'^2_y})]\\
+\frac{\partial (\overline{u_x'B'_y-u_y'B_x'})}{\partial y}-\frac{\partial \overline{(u_z'B_x'-u_x'B_z')}}{\partial z}\\
\Delta^{-1}[-(\partial_{yy}+\partial_{zz})(\overline{u_y'B_z'}- \overline{u_z' B_y'})]
\end{bmatrix}
\label{LRSCKeq}
\end{equation}\\

. 

In a similar manner, for the purpose of integration the fluctuation covariance equation \eqref{compositecovarianceeq} is written in terms of cross stream components of velocity and magnetic field and cross stream components of curl of velocity and of magnetic field. 
To this end, the
fluctuation state variable is written as 
$\bv{\phi}=[u_y', \omega_y', B_y', \zeta_y']^{T}$ with the $\omega'_y$ and $\zeta'_y$ defined as:\\
 
\begin{equation}\omega_y'=\partial_z u_x'- \partial_x u_z'\end{equation}
\begin{equation} \zeta'_{y}= \partial_z B_x'-\partial_x B_z'.
\end{equation}\\

The ensemble average fluctuation covariance  $\bv{C}\equiv<\bv{\phi \otimes\phi}>$ is expressed using these variables and both
$\bv{Q_{u'u'}}$ and $\bv{Q_{B'B'}}$ are  consistently transformed \citep{Kim Langmuir, Farrell-Ioannou-2012}.  The Lyapunov equation \eqref{compositecovarianceeq}
is then integrated in these variables.

\section{S3T stability formulation}
Assuming an equilibrium S3T state, $(\bv{\Gamma}_e, \bv{C}_e)$, in which the LHS of \eqref{compositemeaneq} and \eqref{compositecovarianceeq} vanish:\\
\begin{equation}
\bv{\Gamma}_e=\begin{bmatrix} \overline{u}_{xe} \\ \Psi_e \\ \overline{B}_{xe} \\ \Xi_e
\end{bmatrix}
\end{equation}\\
and following the S3T stability formulation presented in \citet{Farrell-Ioannou-2012,Farrell 2019}, perturbation equations linearized around the SSD equilibrium state  ($\bv{\Gamma}_e$, $\bv{C}_e$) can be obtained:
\begin{equation}\partial_t(\delta \bv{\Gamma})=\sum_{i}^{} \frac{\partial \bv{G}}{\partial \Gamma_i}|_{\Gamma_{e}} \delta \Gamma_i+ \bv{L}_{\mathbf \Gamma}\delta \bv{C}
\label{meanS3Tlinear}
\end{equation}
\begin{equation}\partial_t(\delta \bv{C})=\bv{A}(\bv{\Gamma}_{e})\delta \bv{C}+ \delta \bv{C} \bv{A}(\bv{\Gamma}_{e})^{\dagger}+ \delta \bv{A} \bv{C}_{e}+\bv{C}_{e}\delta \bv{A}^{\dagger}\label{covarianceS3Tlinear}\end{equation}
where 
\begin{equation}\delta \bv{A}=\bv{A}(\bv{\Gamma}_e+ \delta \bv{\Gamma})-\bv{A}(\bv{\Gamma_e}).
\end{equation}\\

Equations \eqref{meanS3Tlinear} and \eqref{covarianceS3Tlinear} comprise the formulation of the linear perturbation S3T dynamics.\\

\section{Stability analysis of the composite velocity and magnetic field RSS}
\label{compositeinstabilityresultssection}
In this paper, we focus on the SSD formulation for MHD Keplerian turbulence with zero imposed mean field. Our SSD equilibrium then consists of $(\bv \Gamma_e, \bv C_e)$ with $\bv \Gamma_e$ of the form
\begin{equation} \bv{\Gamma}_e=
\begin{bmatrix}
\overline{u}_{xe}\\ 0 \\ 0 \\ 0
\end{bmatrix}
\end{equation}While in non-conducting Couette flow the S3T SSD supports  instabilities with RSS structure that are supported by the velocity state alone \citep{Farrell-Ioannou-2012, Farrell-Ioannou-2016-bifur},   we find that both the velocity field and the magnetic field participate in destabilizing the composite RSS in turbulent conducting Keplerian flow.  
 The channel domain size in $x$,$y$, and $z$ are $Lx=1.75 \pi$, $Ly=2$, and $Lz=1.2\pi$, respectively. Domain size in x and z are chosen such that it satisfies minimal channel size and ratio necessary for supporting a self-sustaining process \citep{Hamilton-Kim-Waleffe-1995, Moehlis-Faisst-Eckhardt-2004}. We  use Fourier series to represent fluctuations in the streamwise direction, x, and the spanwise direction, z. 8  streamwise wavenumbers and $8$ spanwise wavenumbers are retained in x and z along with $Ny=25$ grid points in $y$.
For convenience, $\bv{Q}_{\bv{u'u'}}$ and $\bv{Q}_{\bv{B'B'}}$
are replaced by $\hat{\bv{Q}_{\bv{u'u'}}}$ and $\hat{\bv{Q}_{\bv{B'B'}}}$ such that $\epsilon = 1$ results in volume averaged RMS
fluctuation velocity  and magnetic field being  $0.01\%$ of the maximum velocity of the Keplerian profile. Explicitly, $[\sqrt{\overline{u_x'^2+u_y'^2+u_z'^2}}]_{y,z}=0.0001*\frac{3}{2}=0.00015$ and $[\sqrt{\overline{B_x'^2+B_y'^2+B_z'^2}}]_{y,z}=0.0001\cdot \frac{3}{2}=0.00015$. Results are presented for $Re=Re_m=400$.
In our study, the velocity and magnetic fluctuations are excited with equal energy, so that a single parameter $\epsilon$ sets the amplitude of both.

\begin{figure}
\centering{
\begin{subfigure}{0.75\textwidth} 
\centering{\caption{}\includegraphics[width=0.75\linewidth]{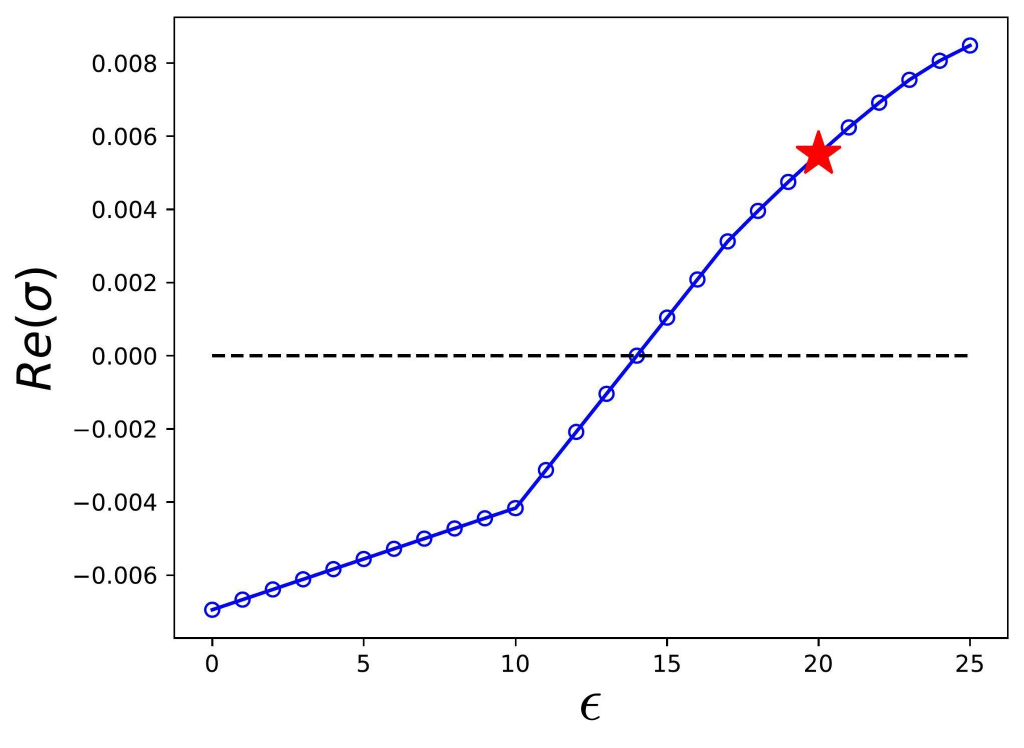}
\label{fig:1a}} 
\end{subfigure}
\begin{subfigure}{0.75\textwidth}\centering{ \caption{}
\includegraphics[width=0.75\linewidth]{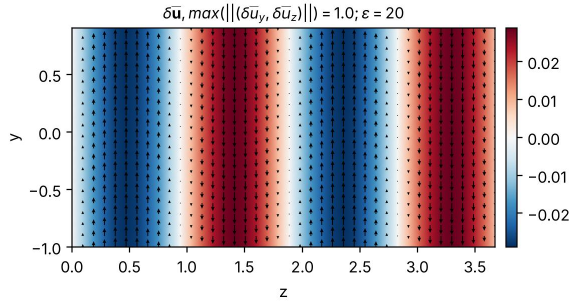}} 
\end{subfigure}
\begin{subfigure}{0.75\textwidth} \centering{
\caption{}
\includegraphics[width=0.75\linewidth]{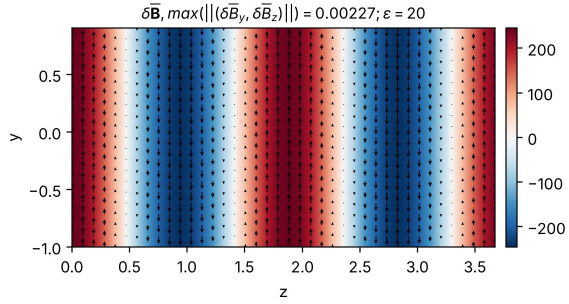}}
\end{subfigure}
}
\caption{Panel(a): stability diagram for pure SSD instability in parameter space $\epsilon$. Panel (b): streamwise velocity contours and spanwise/cross-stream velocity vectors of most unstable eigenmode. Panel (c): streamwise magnetic field  contours and spanwise/cross-stream magnetic field vectors of most unstable eigenmode. Eigenfunction structures have been normalized so that the maximum magnitude of the roll velocity, $(\delta\overline{u}_y,\delta\overline{u}_z)$, is unity. 
The location of the unstable mode is indicated with a star in panel $(a)$
 \label{fig:compositeinstability}}
\end{figure}

The stability diagram for turbulence excitation parameter $\epsilon$ is shown in panel $(a)$ of figure \ref{fig:compositeinstability}. 
Panel (b) and (c) of this figure show the velocity field structure $\delta{\overline{\bv{u}}}$ and magnetic field structure $\delta{\overline{\bv{B}}}$ of the unstable eigenmode at parameter values $\epsilon=20$ (indicated by a star in panel $(a)$ of figure \ref{fig:compositeinstability}).  It is noteworthy that the velocity and magnetic field components of the RSS have the structure obtained in channel solution of magnetorotational instability (MRI), \citep{Goodman1994}.
The composite RSS eigenmode of the linearized SSD equations \eqref{meanS3Tlinear} and \eqref{covarianceS3Tlinear} crosses the stability boundary at approximately $\epsilon_c \approx 14$. This corresponds to an RMS magnetic field supported by $<\bv{B'  B'^{\dagger}}>$ of approximately $\sqrt{[\overline{B'^2_{xeq}+B'^2_{yeq}+B'^2_{zeq}}]_{y,z}}\approx\sqrt{14}*0.00015 \approx0.00056$. In our dimensionless MHD Keplerian dynamics at  $Re=400,Re_m=400$, the MRI becomes unstable when the mean spanwise (vertical) field reaches $\overline{B}_{ze} \approx 0.0076$. 
Thus, in the pure SSD instability case, 
the RMS magnetic field required to support pure SSD instability is only  $0.00056/0.0076\approx 0.0737 $ or $7.37$ percent of the mean background field needed for MRI. This substantial reduction in the required field amplitude indicates that the SSD instability provides a competitive mechanism for angular momentum transport when compared to the classical MRI mechanism. 
This SSD instability arises from the interaction between the first and second cumulants, rather than from a preexisting imposed mean magnetic field  $\overline{B}_z$ as required by the MRI. We refer to this instability as the SSD instability from here on.

\label{S3Tinstabiltysection}
\section{Equilibration of SSD instabilities in the S3T SSD}
\begin{figure}
\centering{
\includegraphics[width=\linewidth]{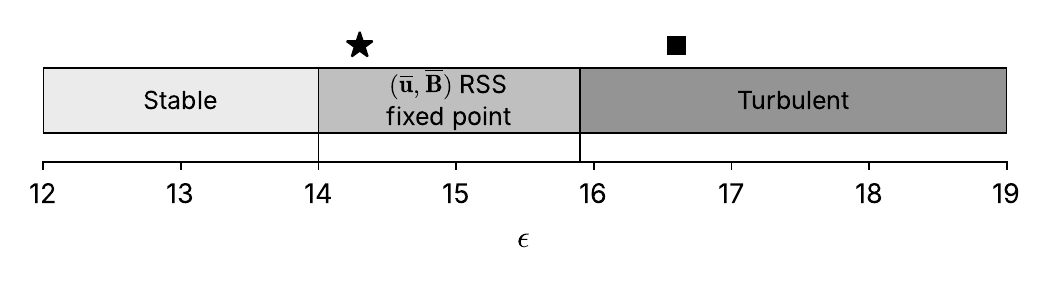}

}
\caption{Equilibrium regime diagram as a function of $\epsilon$ at $Re=Re_m=400$: the S3T SSD is stable for $\epsilon\lesssim14$, equilibrates to a fixed point RSS supporting both $\overline{\bv{u}}$ and $\overline{\bv{B}}$ for $14\lesssim\epsilon\lesssim15.9$, and transitions to turbulence for $\epsilon\gtrsim15.9$. The star and square mark the fixed point ($\epsilon=14.3$) and turbulent ($\epsilon=16.6$) cases examined below.} 
	\label{fig:equilibriumregime}
\end{figure}

The S3T SSD is a nonlinear system with an  equilibration mechanism consistent with its underlying  MHD dynamics.  Perturbing the MHD Keplerian S3T SSD model
with unstable RSS eigenmodes results in establishing a finite-amplitude equilibrium that may take the form of
a fixed-point RSS, a spatially coherent time-dependent state or a turbulent state depending on
parameter values. As a summary of our findings and to set the stage for presenting our
results, an equilibrium structure diagram as a function of $\epsilon$ is shown in figure \ref{fig:equilibriumregime}. 
We turn now to examine salient aspects of these equilibrium regimes.
Fixed point equilibria exist for weakly unstable SSD regimes with $\epsilon$ in the range $14 \leq \epsilon \leq 15.9$. When SSD modes become more strongly unstable, the composite RSS becomes unstable to spanwise asymmetric perturbations and eventually transitions to a turbulent state.

\begin{figure}
\centering{
\begin{subfigure}{0.75\textwidth}\centering{ \caption{}
\includegraphics[width=\linewidth]{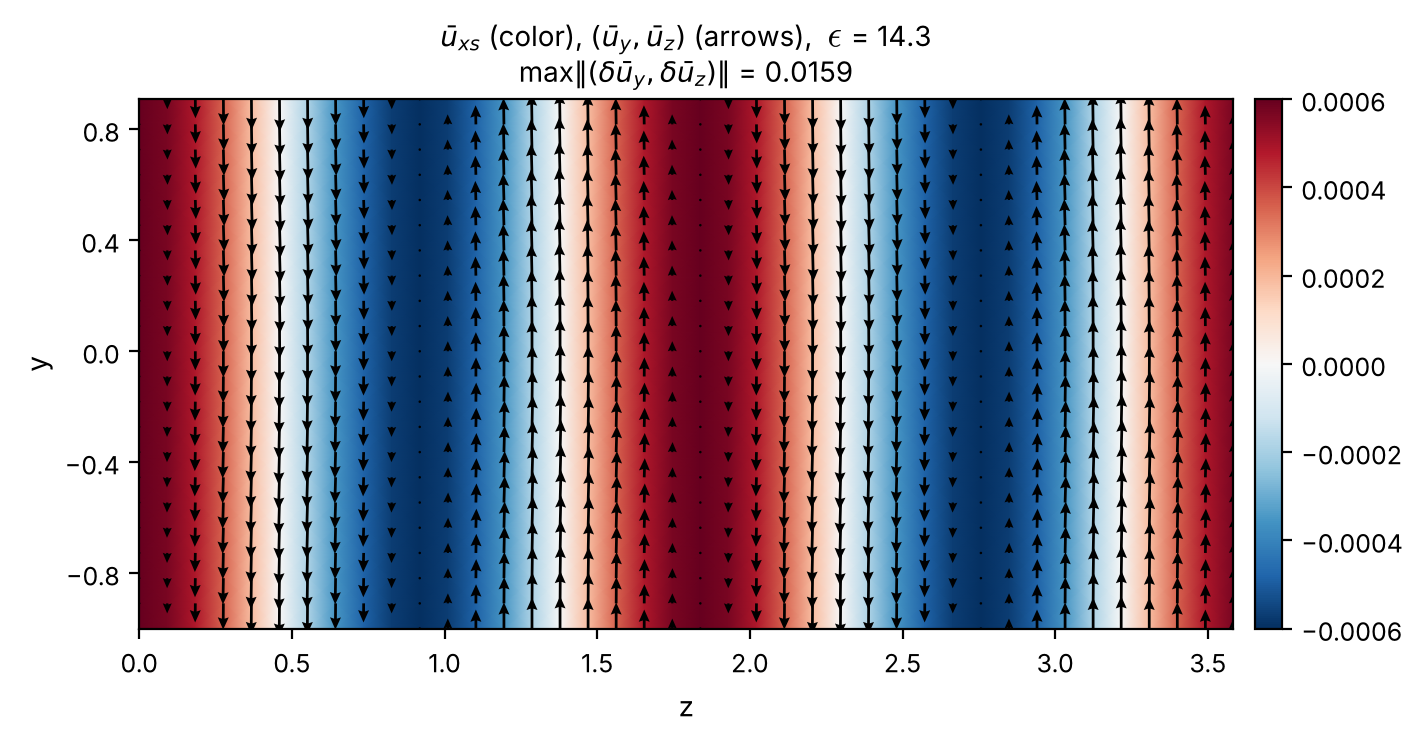}} 
\end{subfigure}
\begin{subfigure}{0.75\textwidth} \centering{
\caption{}
\includegraphics[width=\linewidth]{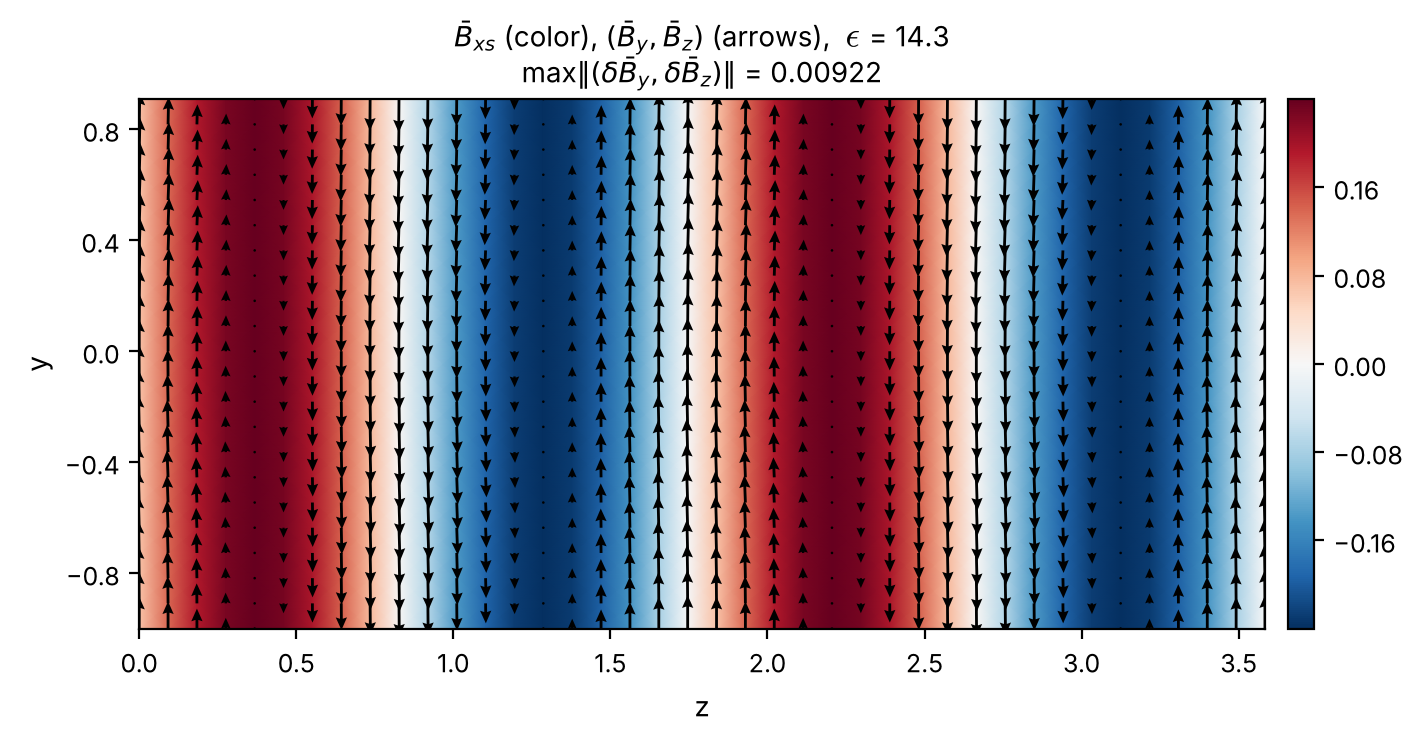}}
\end{subfigure}
}
\caption{Fixed point equilibrium channel solution supporting finite amplitude components in both the mean velocity field $\overline{\bv{u}}$ and the mean magnetic field $\overline{\bv{B}}$. (a) Streak velocity $\overline{u}_{xs}=\overline{u}_x-[\overline{u}_x]_z$ (colour) and roll velocity $(\overline{u}_{y},\overline{u}_z)$ (vectors). (b) Streak magnetic field $\overline{B}_{xs}=\overline{B}_x-[\overline{B}_x]_z$ (colour) and roll magnetic field $(\overline{B}_y,\overline{B}_z)$ (vectors). Parameters: $\epsilon=14.3$, $Re=Re_m=400$.
 \label{fig:fixedpointchannel}}
\end{figure}
\begin{figure}
\centering
\includegraphics[width=\linewidth]{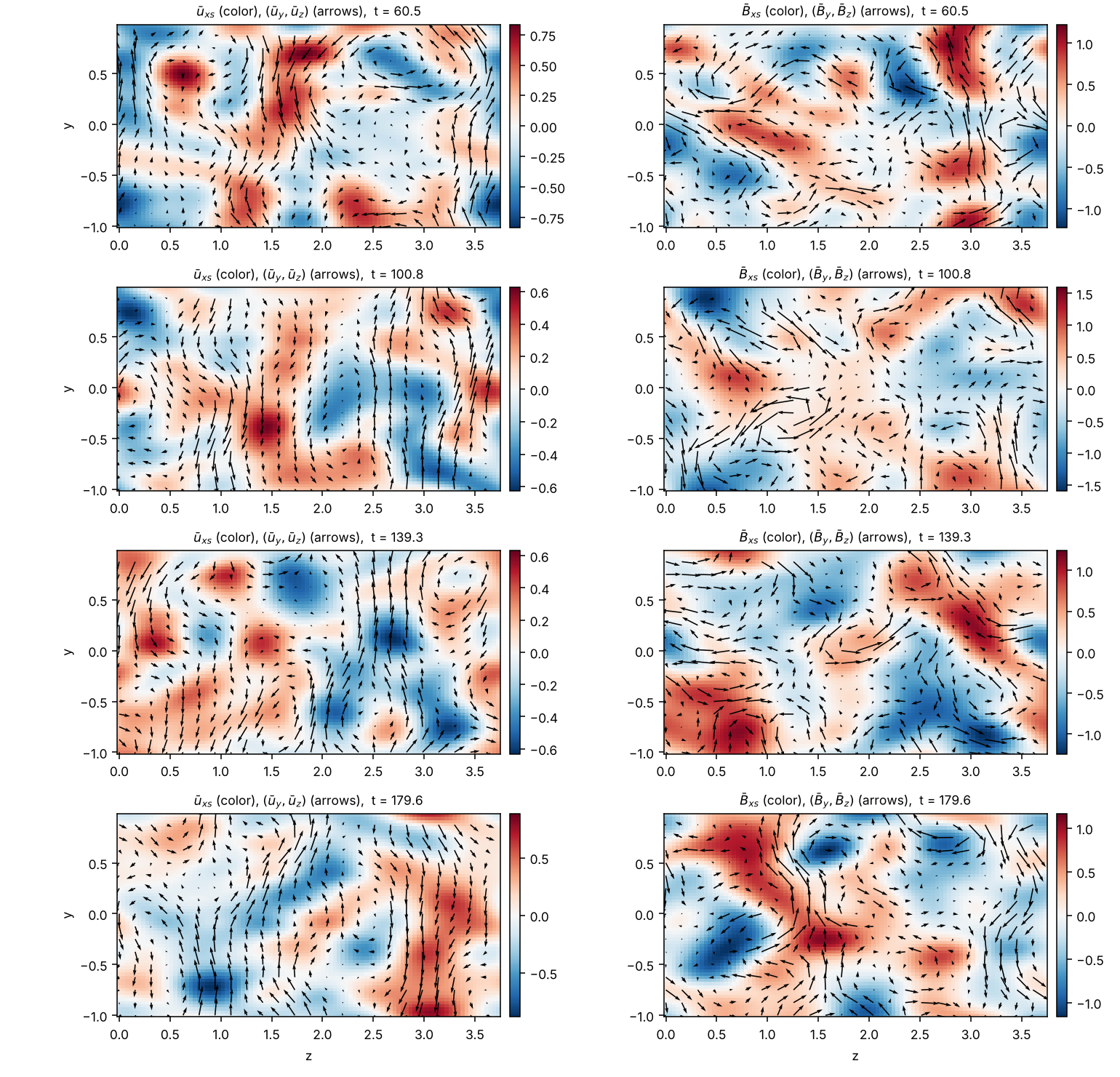}
\caption{Snapshots of a turbulent equilibrium supporting finite amplitude components in both the mean velocity field $\overline{\bv{u}}$ and the mean magnetic field $\overline{\bv{B}}$, at $t=60.5$, $100.8$, $139.3$ and $179.6$ (top to bottom). For each snapshot, on the left: streak velocity $\overline{u}_{xs}=\overline{u}_x-[\overline{u}_x]_z$ (contours) and roll velocity $(\overline{u}_{y},\overline{u}_z)$ (vectors). On the right: streak magnetic field $\overline{B}_{xs}=\overline{B}_x-[\overline{B}_x]_z$ (contours) and roll  magnetic field $(\overline{B}_y,\overline{B}_z)$ (vectors).  Parameters: $\epsilon=16.6$, $Re=Re_m=400$, $L_x=1.75\pi$, $L_y=2$, $L_z=1.2\pi$.}
\label{fig:turbulentsnapshot}
\end{figure}

In figure \ref{fig:fixedpointchannel} is shown the structure of a fixed point equilibrium at $\epsilon=14.3$ in which both a coherent velocity field and  a coherent magnetic field are supported.  In this fixed-point equilibrium channel solution, y components of both the velocity field and the magnetic field of the channel solution structure, along with the $90$ degree phase relation between these components, are similar to the structure of the S3T perturbation instability for these parameters as shown in figure \ref{fig:compositeinstability}. We conclude that the unstable channel solution mode qualitatively predicts the equilibrium structure of the finite amplitude equilibrium.  
Snapshots of a turbulent equilibrium at $\epsilon=16.6$ are shown at four times in figure \ref{fig:turbulentsnapshot}.

\section{Self-sustaining MHD Keplerian turbulence}
\label{sec:ssp}

In wall-bounded shear flow, turbulence persists after the excitation that triggered the transition is removed:
the turbulent state is maintained by a self-sustaining process (SSP) in which the roll--streak structure and the
fluctuations sustain each other \citep{Hamilton-Kim-Waleffe-1995, Farrell-Ioannou-2012}.
More recently, the SSP has been extended to MHD Couette flow, where the SSD supports self-sustaining
turbulence and a self-sustaining dynamo \citep{Kim CouetteMHD}. This extension motivates us to ask whether an
SSP also exists in MHD Keplerian turbulence. In the Keplerian problem, this question has particular significance because
Keplerian flow is linearly stable both in the hydrodynamic limit and in the MHD equations without an imposed
field.   A self-sustaining turbulent state would provide a mechanism to maintain both angular-momentum transport and a large-scale dynamo with neither external excitation nor an imposed field. For this reason we are motivated to determine whether the composite velocity-magnetic RSS
turbulence obtained in section~\ref{S3Tinstabiltysection} self-sustains.

\begin{figure}
\centering
\includegraphics[width=\linewidth]{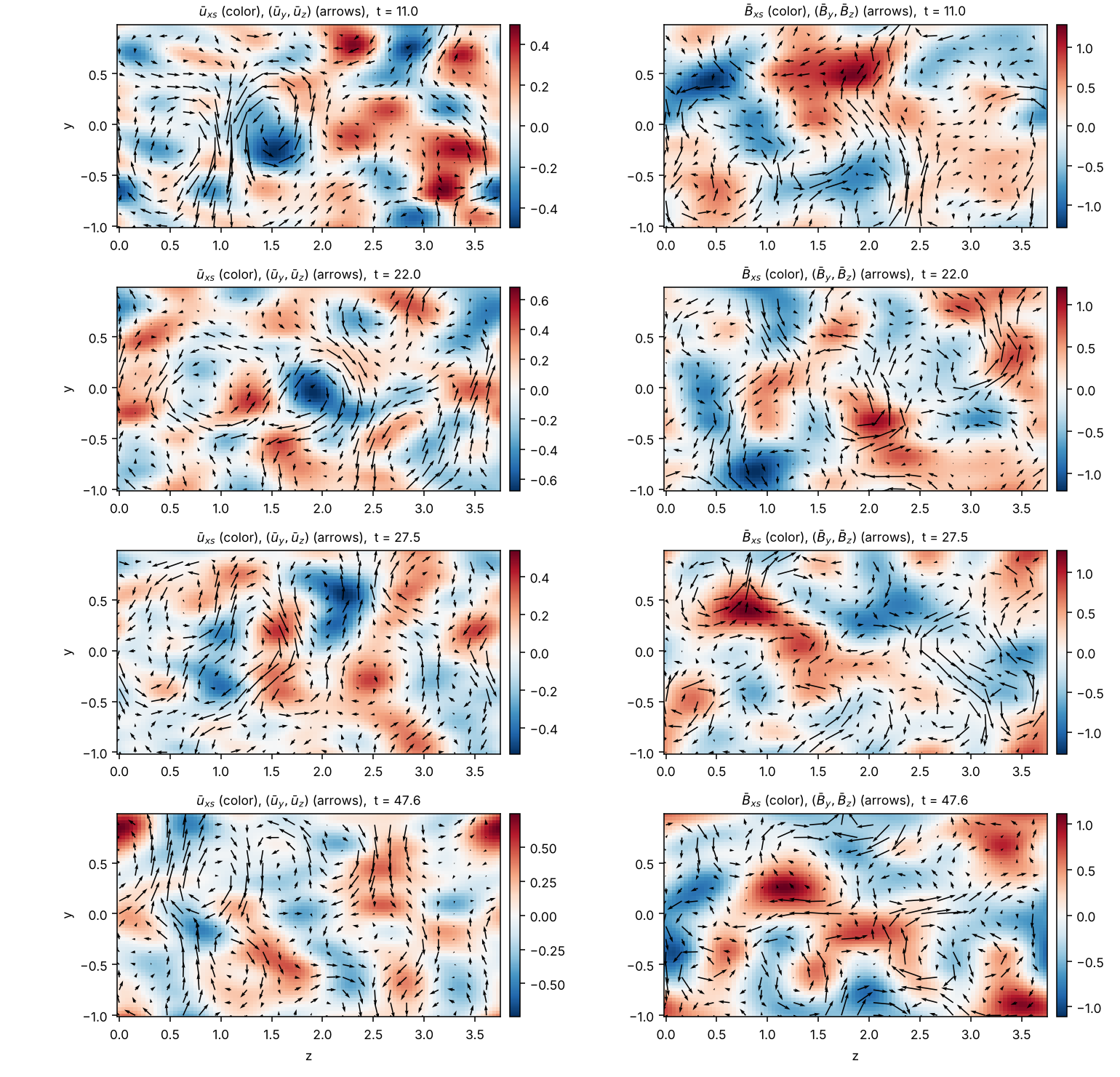}
\caption{Snapshots of self-sustaining S3T SSD turbulence at $\epsilon=0$, at $t-t_{\rm off}=11.0$, $22.0$, $27.5$ and $47.6$ (top to bottom). For each snapshot, left: streak velocity
$\overline{u}_{xs}$ (colour) and roll velocity $(\overline{u}_y,\overline{u}_z)$ (vectors); right: streak magnetic field
$\overline{B}_{xs}$ (colour) and roll magnetic field $(\overline{B}_y,\overline{B}_z)$ (vectors).
$Re=Re_m=400$, $L_x=1.75\pi$, $L_y=2$, $L_z=1.2\pi$.}
\label{fig:ssdsnap}
\end{figure}

\begin{figure}
\centering
\includegraphics[width=\linewidth]{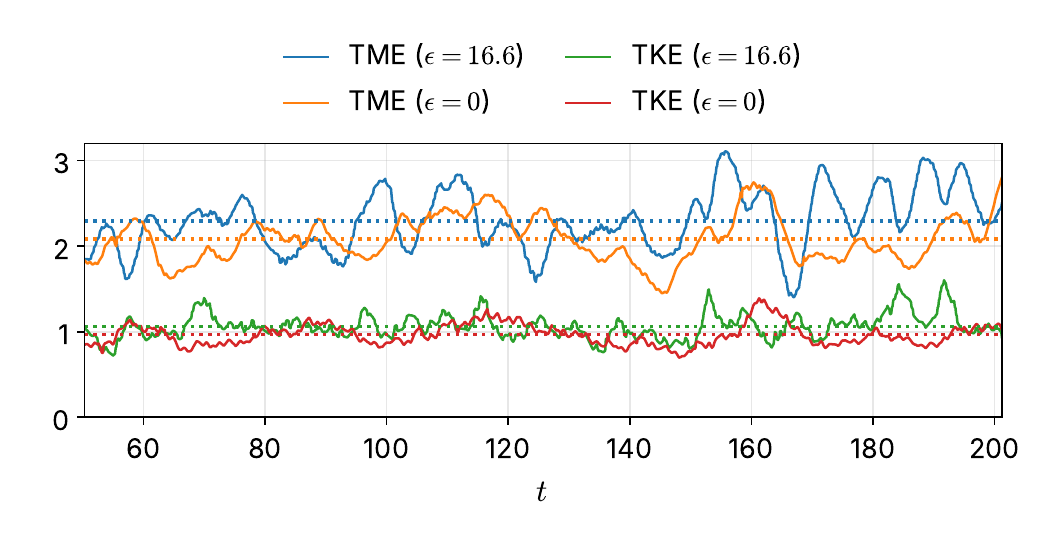}
\caption{Time series of TKE and TME as a turbulence diagnostic for two cases: SSD turbulence with
the background turbulence excitation  used to trigger the transition to the turbulent state
retained $(\epsilon=16.6)$, and self-sustaining SSD turbulence after the instigating excitation has
been removed $(\epsilon=0)$; $Re=Re_m=400$.}
\label{fig:ssp}
\end{figure}

To answer this question we first establish a turbulent state by exciting with a finite value of $\epsilon$ and then set $\epsilon=0$. Removing the stochastic excitation
$\epsilon\bv{Q}$ from the covariance equation \eqref{compositecovarianceeq} yields the autonomous S3T system:
\begin{equation}
\partial_t \bv{\Gamma}=\bv{G}(\bv{\Gamma})+\bv{L}_{\mathbf{\Gamma}}\bv{C},
\label{eq:ssp_mean}
\end{equation}
\begin{equation}
\partial_t \bv{C}=\bv{A}(\bv{\Gamma}) \bv{C} +\bv{C} \bv{A}(\bv{\Gamma})^{\dagger}.
\label{eq:ssp_cov}
\end{equation}
With $\epsilon=0$ the covariance equation \eqref{eq:ssp_cov} is homogeneous in $\bv{C}$: the fluctuations receive
no energy from the excitation, and can be maintained only by transfer of energy from the mean flow by the time-dependent operator
$\bv{A}(\bv{\Gamma}(t))$ \citep{Farrell-Ioannou-2012}.
We find that all turbulent equilibria in our simulations are self-sustaining. Shown
in figure \ref{fig:ssdsnap} are representative snapshots of self-sustaining turbulence. For example, the S3T SSD MHD Keplerian dynamics at $\epsilon=16.6$ equilibrates to a turbulent state. Upon removing the stochastic
forcing by setting $\epsilon=0$, this tubulent state persists as verified by comparison between
time series of the fluctuation energies, TKE and TME, of these turbulent states shown in figure \ref{fig:ssp}. Fluctuation energies, TKE and TME, are defined as:
\begin{equation}
\mathrm{TKE}(t)=\tfrac12\big[u_x'^2+u_y'^2+u_z'^2\big]_{x,y,z},
\label{eq:tke_def}
\end{equation}
\begin{equation}
\mathrm{TME}(t)=\tfrac12\big[B_x'^2+B_y'^2+B_z'^2\big]_{x,y,z}.
\label{eq:tme_def}
\end{equation}
While the average TKE and TME are slightly greater when $\epsilon=16.6$ than when $\epsilon=0$, both are sustained
primarily by the same SSP. Slightly greater
TKE and TME is to be expected in the case with stochastic forcing as $\epsilon$ directly injects energy into the
perturbation covariance $\bv C$.

\FloatBarrier
\section{Zonal flows across equilibrium regimes}
\label{sec:zonal}
\begin{figure}
\centering{
\includegraphics[width=0.75\linewidth]{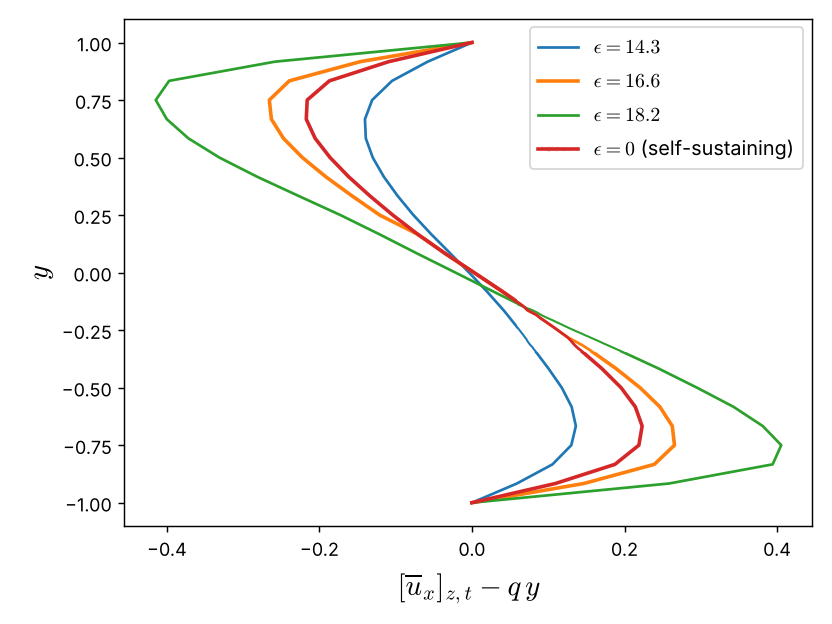}

}
\caption{Deviation of the equilibrated mean streamwise velocity from the Keplerian profile, $[\overline{u}_x]_{z,t}-\frac{3}{2}y$, for the fixed point at $\epsilon=14.3$, the turbulent equilibria at $\epsilon=16.6$ and $\epsilon=18.2$, and self-sustaining turbulence at $\epsilon=0$ (excitation removed after transition at $\epsilon=16.6$). $Re=Re_m=400$.} 
	\label{jetcompareepsilons}
\end{figure}

While the shearing-box set up constrains the domain-scale velocity difference to remain equal to its initial Keplerian value, $\overline{u}_x(y+Ly)-\overline{u}_x=\frac{3}{2}Ly$,
it is still of interest to examine how the Keplerian shear is modified locally within the channel. We consider departures of the equilibrated profile from the background Keplerian profile, $[\overline{u}_x]_z-\frac{3}{2}y$, between the radial boundaries at $y=-1$ and $y=1$.\\
 Shown in figure \ref{jetcompareepsilons} are the equilibrated profiles $[\overline{u}_x]_z-\frac{3}{2}y$ for the fixed point at $\epsilon=14.3$, the turbulent equilibria at $\epsilon=16.6$ and $\epsilon=18.2$, and the self-sustaining turbulence obtained by setting $\epsilon=0$ after transition to turbulence at $\epsilon=16.6$ (section~\ref{sec:ssp}). Alternating negative and positive signed jets are seen in each of the cases. Growth rates of composite velocity-magnetic field structures are stronger with larger value of $\epsilon$. As expected, the amplitude of the alternating positive and negative jets increases with $\epsilon$. Such jet-like structures— often referred to as zonal flows—have also been reported in earlier studies of the equilibration of MRI driven turbulence \citep{Bai-Stone-2014, Johansen-Youdin-Klahr-2009, Kunz-Lesur-2013}.  These studies attribute the emergence of alternating zonal jets to an inverse cascade. In the S3T formulation, however, the fluctuation--fluctuation nonlinearity responsible for the inverse cascade is not retained. The emergence of these jets in our S3T formulated dynamics therefore shows that their formation does not require an inverse cascade. This is demonstrated most clearly by the self-sustaining case, $\epsilon=0$, in which the fluctuation--fluctuation nonlinearity is eliminated completely from the fluctuation equations. Although the jets are slightly weaker in amplitude than in the forced turbulent equilibrium at $\epsilon=16.6$, they are retained with the same structure (figure~\ref{jetcompareepsilons}). We conclude that the zonal flows instead arise from the interaction between the mean flow (first cumulant) and the fluctuation covariance (second cumulant), rather than from an inverse cascade.

\FloatBarrier
\section{Mechanisms maintaining the velocity component in turbulent MHD Keplerian RSS}
\label{sec:maint}
We now consider the physical mechanisms maintaining the composite RSS in self-sustaining MHD Keplerian turbulence
and relate these to the mechanisms maintaining the composite RSS in MHD Couette turbulence \citep{Kim CouetteMHD}.
Understanding these mechanisms is important because the composite RSS gives rise to both the angular-momentum transport and
the large-scale dynamo. Following \citet{Kim CouetteMHD}, the mechanisms are examined using balance equations for the
streak velocity, $\overline{u}_{xs}\equiv\overline{u}_x-[\overline{u}_x]_z$, the roll vorticity,
$\overline{\omega}_{xr}\equiv\overline{\omega}_x-[\overline{\omega}_x]_z$, the streak magnetic field,
$\overline{B}_{xs}\equiv\overline{B}_x-[\overline{B}_x]_z$, and the roll current density,
$\overline{\zeta}_{xr}\equiv\overline{\zeta}_x-[\overline{\zeta}_x]_z$, where the streamwise components of the mean
vorticity and current density are $\overline{\omega}_x=-\partial_z \overline{u}_y+\partial_y \overline{u}_z$ and
$\overline{\zeta}_x=-\partial_z \overline{B}_y+\partial_y \overline{B}_z$. Here we report also maintenance diagnostics obtained from the self-sustaining turbulence of the DNS solution, after the
excitation has been removed. The DNS integrates the MHD equations \eqref{dimlessmomeq}--\eqref{dimlessinductioneq} with
the fluctuation--fluctuation nonlinearity retained, rather than parameterized as in the S3T SSD. Performing
the diagnostics on the DNS solutions therefore allows us to verify that the self-sustaining turbulence solutions
identified using the SSD are physical solutions maintaining the turbulence when all terms in the dynamics are retained. The velocity
component of the RSS is considered in this section and the magnetic field component in section~\ref{sec:maintB}.

We first study maintenance of the streak velocity component of the RSS, $\overline{u}_{xs}$, for which the balance equation is:\\
\begin{equation}
\begin{split}
\partial_t \overline{u}_{xs}=-(\overline{u}_y(\partial_y \overline{u}_x)-[\overline{u}_y(\partial_y \overline{u}_x)]_z)-(\overline{u}_z(\partial_z \overline{u}_x)-[\overline{u}_z(\partial_z \overline{u}_x)]_z)\\-([u_y'(\partial_y u_x')]_{x}-[u_y'(\partial_y u_x')]_{x,z})-([u_z'(\partial_z u_x')]_{x}-[u_z'(\partial_z u_x')]_{x,z})+\Delta_1 \frac{\overline{u}_{xs}}{Re}\\-2\partial_z{\Psi}+ (\overline{B}_y(\partial_y\overline{B}_x)-[\overline{B}_y(\partial_y\overline{B}_x)]_{z})+(\overline{B}_z(\partial_z\overline{B}_x)-[\overline{B}_z(\partial_z\overline{B}_x)]_{z})
\\
+([B'_y(\partial_yB'_x)]_{x}-[B'_y(\partial_yB'_x)]_{x,z})+([B'_z(\partial_zB'_x)]_{x}-[B'_z(\partial_zB'_x)]_{x,z})
\end{split}
\end{equation}\\

Because streaks of both signs occur,  obtaining a linear measure of streak
forcing requires multiplying each term by the local $sign(\overline{u}_{xs})$. Equations for physically distinct terms in the dynamics maintaining $\overline{u}_{xs}$ are:\\

\begin{equation}I_A=sign(\overline{u}_{xs})\cdot(-(\overline{u}_y(\partial_y \overline{u}_x)-[\overline{u}_y(\partial_y \overline{u}_x)]_z)-(\overline{u}_z(\partial_z \overline{u}_x)-[\overline{u}_z(\partial_z \overline{u}_x)]_z))\end{equation}
\begin{equation}
I_B=sign(\overline{u}_{xs})\cdot(-([u_y'(\partial_y u_x')]_{x}-[u_y'(\partial_y u_x')]_{x,z})-([u_z'(\partial_z u_x')]_{x}-[u_z'(\partial_z u_x')]_{x,z}))
\end{equation}
\begin{equation}
I_C=sign(\overline{u}_{xs})\cdot(\frac{1}{Re}\Delta_1 \overline{u}_{xs})
\end{equation}
\begin{equation}
I_{D}=sign(\overline{u}_{xs})\cdot (-2 \partial_z \Psi )
\end{equation}
\begin{equation}
I_E=sign(\overline{u}_{xs})\cdot ( (\overline{B}_y(\partial_y\overline{B}_x)-[\overline{B}_y(\partial_y\overline{B}_x)]_{z})+(\overline{B}_z(\partial_z\overline{B}_x)-[\overline{B}_z(\partial_z\overline{B}_x)]_{z}))
\end{equation}

\begin{equation}
I_F= sign(\overline{u}_{xs})\cdot (([B'_y(\partial_yB'_x)]_{x}-[B'_y(\partial_yB'_x)]_{x,z})+([B'_z(\partial_zB'_x)]_{x}-[B'_z(\partial_zB'_x)]_{x,z}))
\end{equation}
\\

The components of streak velocity forcing are identified as lift-up, $(I_A)$, Reynolds stress divergence, $(I_B)$, viscous damping, $(I_C)$, Coriolis force, $(I_D)$, 
magnetic tension force due to mean magnetic field, $(I_E)$, and Maxwell stress divergence, $(I_F)$.

\begin{figure}
\centering\includegraphics[width=\linewidth]{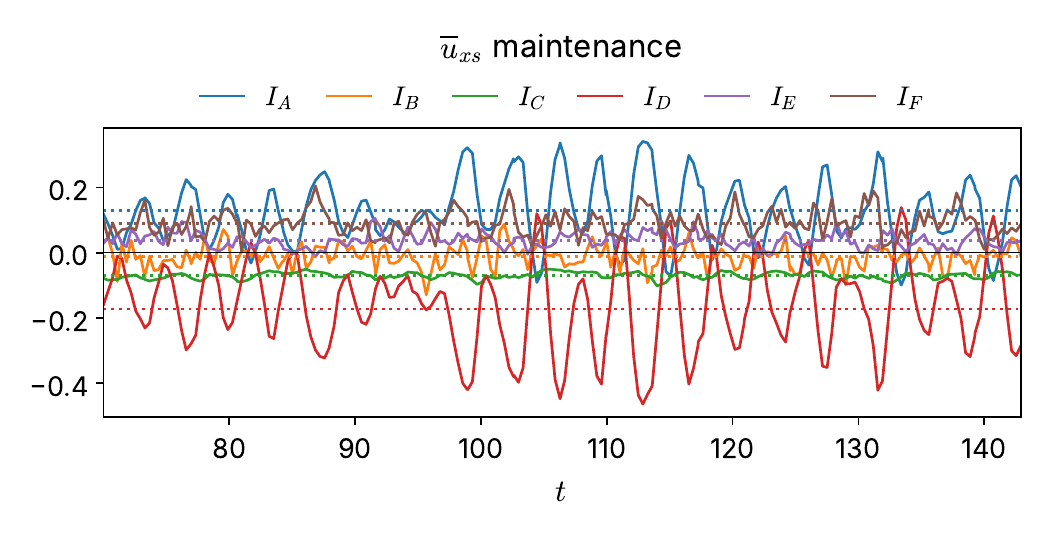}
\caption{Equilibrium balance for the streak velocity, $\overline{u}_{xs}$, maintenance in self-sustaining DNS turbulence showing the lift-up term, $I_A(y,z,t)$, Reynolds stress divergence term, $I_B(y,z,t)$, dissipation, $I_C(y,z,t)$, Coriolis force, $I_D(y,z,t)$, magnetic tension due to mean magnetic field, $I_E(y,z,t)$, and divergence of Maxwell stress, $I_F(y,z,t)$, averaged in $y$ and $z$. The dominant balance is positive contributions from lift-up and the divergence of Maxwell stress balancing negative contributions from the Coriolis force and dissipation. $Re=Re_m=400$, $L_x=3.5\pi$, $L_y=2$, $L_z=3.6\pi$.}
\label{fig:maint_us}
\end{figure}

Time series of the spatially averaged diagnostics, $I_A$--$I_F$, shown in figure~\ref{fig:maint_us}, reveal that the
dominant balance is between the lift-up process, $I_A$, and the Coriolis force, $I_D$. Unlike in MHD Couette
turbulence, lift-up alone does not maintain the streak velocity: lift-up by the background shear, $I_A$, is
opposed by the Coriolis force, $I_D$. For example, for the Keplerian shear, $q=3/2$, the Coriolis
force exceeds lift-up by the factor $2/q=4/3$, so that the net forcing by lift-up of the Keplerian shear and the Coriolis
force is negative
($I_A+I_D<0$). The additional positive forcing required to maintain the streak against
the Coriolis force and viscous dissipation, $I_C$, is supplied by the second cumulant through the Maxwell stress
divergence, $I_F$. The Reynolds stress divergence, $I_B$, and the tension of the mean magnetic field, $I_E$, are
relatively small quantitatively. In contrast to the streak velocity force balance in wall-bounded shear flow and in MHD
Couette turbulence, in which the fluctuation--fluctuation stresses act down-gradient on the streak, here the net
fluctuation--fluctuation forcing, $I_B+I_F$, is positive, and it comes from the Maxwell stress rather than from the
Reynolds stress, at least in the unit magnetic Prandtl number limit, $Pr_m=Re_m/Re=1$, considered here. The positive contribution of $I_F$ indicates up-gradient transport by the fluctuation magnetic field, $\bv{B}'$,
which reinforces the streak velocity, $\overline{u}_{xs}$. %
This difference from Couette turbulence reflects how the fluctuations are organized. In MHD
Couette turbulence the streak velocity shears the background turbulence, in both the velocity and the magnetic field,
so that the fluctuation velocity and magnetic field become systematically correlated in such a way that their Reynolds
and Maxwell stresses act down-gradient on the streak and extract energy from it. In MHD Keplerian turbulence, the fluctuation magnetic field becomes systematically correlated in such a way that
its Maxwell stress acts up-gradient on the streak velocity, supplying the forcing to oppose dissipation and the Coriolis force that lift-up alone cannot provide.

 We now consider the roll vorticity, $\overline{\omega}_{xr}$, maintenance as a diagnostic of the roll vorticity forcing.
The roll vorticity forcing balance is:

\begin{equation}
\begin{split}
\partial_t \overline{\omega}_{xr}=-((\overline{u}_y\partial_y + \overline{u}_z \partial_z)\overline{\omega}_{x}-[(\overline{u}_y\partial_y + \overline{u}_z \partial_z) \overline{\omega}_{x}]_z) +(\partial_{zz}-\partial_{yy})([u_y'u_z']_x-[u_y'u_z']_{x,z})\\- \partial_{yz}([u_z'u_z']_x-[u_y'u_y']_x)+\Delta_1\frac{\overline{\omega}_{xr}}{Re}+2 \partial_z \overline{u}_{xs}+(\partial_{yy}-\partial_{zz})(\overline{B}_y\overline{B}_z-[\overline{B}_y\overline{B}_z]_z)\\+\partial_{yz}(\overline{B}_z\overline{B}_z-\overline{B}_y\overline{B}_y)+   (\partial_{yy}-\partial_{zz})([B'_yB'_z]_x-[B'_yB'_z]_{x,z})+\partial_{yz}([B'_zB'_z]_x-[B'_yB'_y]_x).
\end{split}
\end{equation}\\
As in the above case for the streak velocity maintenance dynamics,  equations for the physically distinct terms in the dynamics maintaining $\overline{\omega}_{xr}$ are:\\ 
\begin{equation}
I_G=sign(\overline{\omega}_{xr})\cdot (-((\overline{u}_y\partial_y + \overline{u}_z \partial_z)\overline{\omega}_{x}-[(\overline{u}_y\partial_y + \overline{u}_z \partial_z) \overline{\omega}_{x}]_z))
\end{equation}
\begin{equation}
I_H=sign(\overline{\omega}_{xr}) \cdot (\partial_{zz}-\partial_{yy})([u_y'u_z']_x-[u_y'u_z']_{x,z})- \partial_{yz}([u_z'u_z']_x-[u_y'u_y']_x)
\end{equation}
\begin{equation}
I_I=sign(\overline{\omega}_{xr}) \cdot \Delta_1\frac{\overline{\omega}_{xr}}{Re}
\end{equation}
\begin{equation}
I_J=sign(\overline{\omega}_{xr}) \cdot 2 \partial_z \overline{u}_{xs}
\end{equation}
\begin{equation}
I_K=sign(\overline{\omega}_{xr}) \cdot ((\partial_{yy}-\partial_{zz})(\overline{B}_y\overline{B}_z-[\overline{B}_y\overline{B}_z]_z)+\partial_{yz}(\overline{B}_z\overline{B}_z-\overline{B}_y\overline{B}_y))
\end{equation}
\begin{equation}
I_L=sign(\overline{\omega}_{xr})\cdot ((\partial_{yy}-\partial_{zz})([B'_yB'_z]_x-[B'_yB'_z]_{x,z})+\partial_{yz}([B'_zB'_z]_x-[B'_yB'_y]_x))
\end{equation}
\\

The components of roll vorticity forcing are identified as advection by mean velocity, ($I_G$), vorticity induced by Reynolds stress, ($I_H$), dissipation, $(I_I)$, vorticity induced by Coriolis, ($I_J$), vorticity induced by magnetic tension force of mean magnetic field, $(I_K)$, and vorticity induced by Maxwell stress, $(I_L)$.

\begin{figure}
\centering\includegraphics[width=\linewidth]{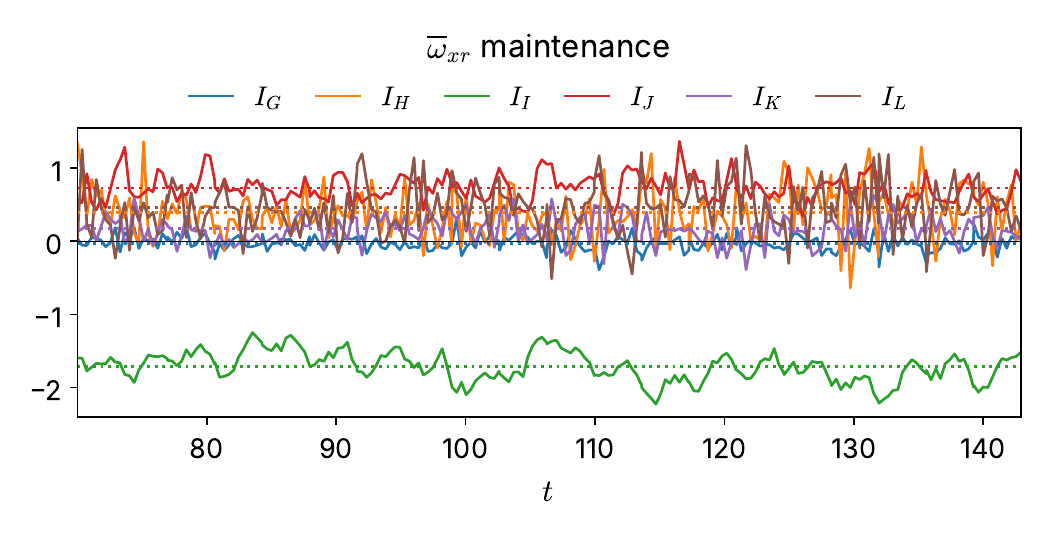}
\caption{Equilibrium balance for the roll vorticity, $\overline{\omega}_{xr}$, maintenance in self-sustaining DNS turbulence showing mean advection, $I_G(y,z,t)$, Reynolds stress torque, $I_H(y,z,t)$, dissipation, $I_I(y,z,t)$, Coriolis, $I_J(y,z,t)$, mean-field torque, $I_K(y,z,t)$, and Maxwell stress torque, $I_L(y,z,t)$, averaged in $y$ and $z$. The dominant balance is positive contributions from the Reynolds stress torque, the Maxwell stress torque and the Coriolis force balancing the negative contribution from dissipation. $Re=Re_m=400$, $L_x=3.5\pi$, $L_y=2$, $L_z=3.6\pi$.}
\label{fig:maint_w}
\end{figure}

Time series of the spatially averaged diagnostics, $I_G$--$I_L$, shown in figure~\ref{fig:maint_w}, reveal that the
balance is between positive contributions from the fluctuation--fluctuation terms and the Coriolis force, $I_J$,
opposed by a negative contribution from dissipation, $I_I$. As in wall-bounded shear flow and in MHD Couette
turbulence, both the Reynolds stress term, $I_H$, and the Maxwell stress term, $I_L$, contribute positively to roll
vorticity maintenance. Unlike in MHD Couette turbulence, the Coriolis force here provides a substantial positive
contribution to the roll vorticity, offsetting nearly half of the negative contribution from dissipation. The
fluctuation velocity and magnetic field are systematically correlated in such a way that their Reynolds and Maxwell
stresses supply the remaining forcing necessary to maintain the roll vorticity against dissipation. In the velocity component of the RSS, the Coriolis force
couples the streak and the roll: the same term that opposes the streak velocity in its balance ($I_D<0$) forces the
roll vorticity ($I_J>0$). The Coriolis force transfers the streak generated by lift-up into the roll.
Thus, unlike in MHD Couette turbulence, in which the roll vorticity is maintained against dissipation solely by the
fluctuation--fluctuation terms, the roll vorticity here is maintained jointly by the fluctuation--fluctuation terms
and by the Coriolis force, $I_J$.

\section{Mechanisms maintaining the magnetic field in turbulent MHD Keplerian RSS}
\label{sec:maintB}
We turn now to examine in a similar manner the physical mechanisms maintaining the magnetic field component of the RSS.
The balance equation for maintenance of the streak magnetic field, $\overline{B}_{xs}=\overline{B}_x-[\overline{B}_x]_z$, is:\\

\begin{equation}
\begin{aligned}
\begin{split}
\partial_t \overline{B}_{xs}=((\partial_y \overline{u}_x)\overline{B}_y-[(\partial_y \overline{u}_x)\overline{B}_y]_{z})+((\partial_z\overline{u}_x)\overline{B}_z-[(\partial_z\overline{u}_x)\overline{B}_z]_z) \\+([(\partial_x u'_x)B'_x]_x-[(\partial_x u'_x)B'_x]_{x,z})+([(\partial_y u'_x)B'_y]_x-[(\partial_y u'_x)B'_y]_{x,z})\\+([(\partial_z u'_x)B'_z]_x-[(\partial_z u'_x)B'_z]_{x,z})-((\partial_y \overline{B}_x)\overline{u}_y-[(\partial_y \overline{B}_x)\overline{u}_y]_{z})\\-((\partial_z \overline{B}_x)\overline{u}_z-[(\partial_z \overline{B}_x)\overline{u}_z]_z)-([(\partial_x B'_x)u'_x]_x-[(\partial_x B'_x)u'_x]_{x,z})\\-([(\partial_y B'_x)u'_y]_x-[{(\partial_y B'_x)u'_y}]_{x,z})-([(\partial_z B'_x)u'_z]_x-[{(\partial_z B'_x)u'_z}]_{x,z})\\+\frac{1}{Re_m}\Delta_1 \overline{B}_{xs}
\end{split}
\end{aligned}
\end{equation}\\

As in the above case for the streak velocity maintenance dynamics,  equations for the physically distinct terms in the dynamics maintaining the streak magnetic field $\overline{B}_{xs}$ are:\\

\begin{equation}
I_{BA1}=sign(\overline{B}_{xs})\cdot \frac{d[\overline{u}_x]_z}{dy}\,\overline{B}_y
\label{IBA1}
\end{equation}
\begin{equation}
I_{BA2}=sign(\overline{B}_{xs})\cdot (((\partial_y \overline{u}_{xs})\overline{B}_y-[(\partial_y \overline{u}_{xs})\overline{B}_y]_{z})+((\partial_z\overline{u}_{xs})\overline{B}_z-[(\partial_z\overline{u}_{xs})\overline{B}_z]_z))
\label{IBA2}
\end{equation}
\begin{equation}
\begin{split}
I_{BB}=sign(\overline{B}_{xs})\cdot (([(\partial_x u'_x)B'_x]_x-[(\partial_x u'_x)B'_x]_{x,z})+([(\partial_y u'_x)B'_y]_x-[(\partial_y u'_x)B'_y]_{x,z})\\+([(\partial_z u'_x)B'_z]_x-[(\partial_z u'_x)B'_z]_{x,z}))
\end{split}
\end{equation}
\begin{equation}
I_{BC}=sign(\overline{B}_{xs})\cdot (-((\partial_y \overline{B}_x)\overline{u}_y-[(\partial_y \overline{B}_x)\overline{u}_y]_{z})\\-((\partial_z \overline{B}_x)\overline{u}_z-[(\partial_z \overline{B}_x)\overline{u}_z]_z))
\end{equation}
\begin{equation}
\begin{split}
I_{BD}=sign(\overline{B}_{xs})\cdot (-([(\partial_x B'_x)u'_x]_x-[(\partial_x B'_x)u'_x]_{x,z})-([(\partial_y B'_x)u'_y]_x-[{(\partial_y B'_x)u'_y}]_{x,z})\\-([(\partial_z B'_x)u'_z]_x-[{(\partial_z B'_x)u'_z}]_{x,z}))
\end{split}
\end{equation}
\begin{equation}
I_{BE}=sign(\overline{B}_{xs})\cdot \frac{1}{Re_m}\Delta_1 \overline{B}_{xs}
\end{equation}
The components of  streak magnetic field forcing are identified as tilting by the background shear, $(I_{BA1})$, tilting by the streak velocity, $(I_{BA2})$, fluctuation tilting, $(I_{BB})$,
mean advection, $(I_{BC})$, fluctuation advection, $(I_{BD})$,
and dissipation, ($I_{BE}$).

\begin{figure}
\centering\includegraphics[width=\linewidth]{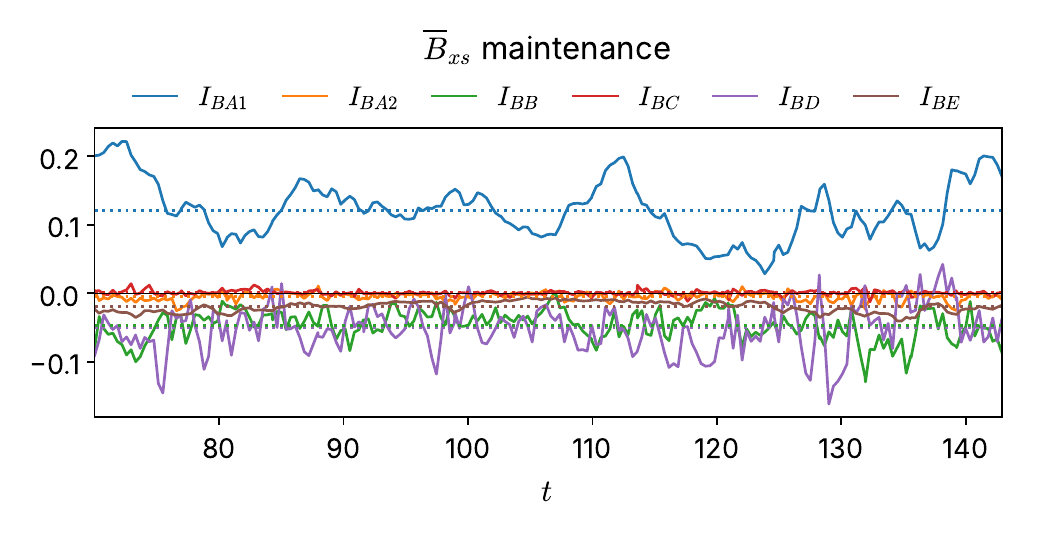}
\caption{Equilibrium balance for the streak magnetic field, $\overline{B}_{xs}$, maintenance in self-sustaining DNS turbulence showing tilting by the background shear, $I_{BA1}(y,z,t)$, tilting by the streak velocity, $I_{BA2}(y,z,t)$, fluctuation tilting, $I_{BB}(y,z,t)$, mean advection, $I_{BC}(y,z,t)$, fluctuation advection, $I_{BD}(y,z,t)$, and dissipation, $I_{BE}(y,z,t)$, averaged in $y$ and $z$. The dominant balance is the positive contribution from tilting by the background shear balancing negative contributions from fluctuation tilting, fluctuation advection and dissipation. $Re=Re_m=400$, $L_x=3.5\pi$, $L_y=2$, $L_z=3.6\pi$.}
\label{fig:maint_Bs}
\end{figure}

Time series of the spatially averaged diagnostics, $I_{BA1}$--$I_{BE}$, shown in figure~\ref{fig:maint_Bs}, reveal
that the streak magnetic field is maintained by tilting of the roll magnetic field by the background shear, $I_{BA1}$,
the $\Omega$-effect, against negative contributions from fluctuation tilting, $I_{BB}$, fluctuation advection,
$I_{BD}$, and dissipation, $I_{BE}$. Tilting by the streak velocity, $I_{BA2}$, and mean advection, $I_{BC}$, are
negligible. Just as the streak velocity draws on the background shear through lift-up, $I_A$, the streak magnetic
field draws on it through tilting, $I_{BA1}$. The negative contributions of fluctuation tilting, $I_{BB}$, and
fluctuation advection, $I_{BD}$, indicate that the fluctuation velocity field, $\bv{u}'$, and the fluctuation
magnetic field, $\bv{B}'$, are systematically correlated in such a way that their electromotive force acts
down-gradient on the streak magnetic field, $\overline{B}_{xs}$, extracting energy from it and transferring this
energy to both $\bv{u}'$ and $\bv{B}'$. %
In contrast to the streak velocity, the mechanism maintaining the
streak magnetic field is the same as that operating in MHD Couette turbulence \citep{Kim CouetteMHD}: a source from
mean tilting of the shear opposed by down-gradient fluctuation--fluctuation terms and dissipation. The
difference is one of proportion: here the fluctuation--fluctuation terms, $I_{BB}+I_{BD}$, remove more of the streak magnetic
field than dissipation does, whereas in MHD Couette turbulence dissipation is the dominant negative term.

 We now form the curl of the magnetic field in the y-z plane, $\overline{\zeta}_x\equiv-\partial_z\overline{B}_y+\partial_y \overline{B}_z$, and take as our diagnostic for the roll current density the quantity $\overline{\zeta}_x$ after removal of its spanwise average, 
$\overline{\zeta}_{xr}\equiv\overline{\zeta}_{x}-[\overline{\zeta}_{x}]_z$. 
The forcing of this quantity, which can be identified as the current density flowing into the y-z plane, has balance:

\begin{equation}
\begin{aligned}
\begin{split}
\partial_t\overline{\zeta}_{xr}=\partial_y((\partial_y\overline{u}_z)\overline{B}_y-[(\partial_y\overline{u}_z)\overline{B}_y]_z)+\partial_y((\partial_z\overline{u}_z)\overline{B}_z-[(\partial_z \overline{u}_z) \overline{B}_z]_{z})-\partial_{z}((\partial_y \overline{u}_y) \overline{B}_y)\\-\partial_z((\partial_z \overline{u}_y) \overline{B}_z)
+\partial_y([ (\partial_x u'_z)B'_x]_x-[(\partial_x u'_z)B'_x]_{x,z})+\partial_y([ (\partial_y u'_z)B'_y]_x-[ (\partial_y u'_z)B'_y]_{x,z})\\+\partial_y([ (\partial_z u'_z )B'_z]_x-[ (\partial_z u'_z )B'_z]_{x,z})-\partial_{z}([ (\partial_x u'_y) B'_x]_x)-\partial_z([ (\partial_y u'_y) B'_y]_x)\\-\partial_z(  [(\partial_z u'_y) B'_z]_x)
+\partial_z((\partial_y \overline{B}_y)\overline{u}_y)+\partial_z((\partial_z\overline{B}_y)\overline{u}_z)-\partial_y( (\partial_y\overline{B}_z)\overline{u}_y-[(\partial_y\overline{B}_z)\overline{u}_y]_z)\\-\partial_y((\partial_z\overline{B}_z)\overline{u}_z-[(\partial_z\overline{B}_z)\overline{u}_z]_{z})+\partial_z([ (\partial_x B'_y)u'_x]_{x})+\partial_z([ (\partial_y B'_y)u'_y]_{x})\\+\partial_z([(\partial_z B'_y)u'_z]_x)-\partial_y([(\partial_x B'_z)u'_x]_x-[(\partial_x B'_z)u'_x]_{x,z})\\-\partial_y([(\partial_y B'_z)u'_y]_x-[(\partial_y B'_z)u'_y]_{x,z})-\partial_y([(\partial_z B'_z)u'_z]_x-[(\partial_z B'_z)u'_z]_{x,z})+\frac{1}{Re_m}\Delta_{1}\overline{\zeta}_{xr}
\end{split}
\end{aligned}
\end{equation}

As in the above case for the streak magnetic field maintenance balance,  equations for the physically distinct terms in the dynamics maintaining $\overline{\zeta}_{xr}$ are:\\ 
\begin{equation}
\begin{split}
I_{BF}=sign(\overline{\zeta}_{xr})\cdot (\partial_y((\partial_y\overline{u}_z)\overline{B}_y-[(\partial_y\overline{u}_z)\overline{B}_y]_z)+\partial_y((\partial_z\overline{u}_z)\overline{B}_z-[(\partial_z \overline{u}_z) \overline{B}_z]_{z})\\-\partial_{z}((\partial_y \overline{u}_y) \overline{B}_y)-\partial_z((\partial_z \overline{u}_y) \overline{B}_z))
\end{split}
\end{equation}
\begin{equation}
\begin{split}
I_{BG}=sign(\overline{\zeta}_{xr})\cdot (\partial_y([ (\partial_x u'_z)B'_x]_x-[(\partial_x u'_z)B'_x]_{x,z})+\partial_y([ (\partial_y u'_z)B'_y]_x-[ (\partial_y u'_z)B'_y]_{x,z})\\+\partial_y([ (\partial_z u'_z )B'_z]_x-[ (\partial_z u'_z )B'_z]_{x,z})-\partial_{z}([ (\partial_x u'_y) B'_x]_x)-\partial_z([ (\partial_y u'_y) B'_y]_x)\\-\partial_z(  [(\partial_z u'_y) B'_z]_x))
\end{split}
\end{equation}

\begin{equation}
\begin{split}
I_{BH}=sign(\overline{\zeta}_{xr}) \cdot (\partial_z((\partial_y \overline{B}_y)\overline{u}_y)+\partial_z((\partial_z\overline{B}_y)\overline{u}_z)-\partial_y( (\partial_y\overline{B}_z)\overline{u}_y-[(\partial_y\overline{B}_z)\overline{u}_y]_z)\\-\partial_y((\partial_z\overline{B}_z)\overline{u}_z-[(\partial_z\overline{B}_z)\overline{u}_z]_{z}))
\end{split}
\end{equation}

\begin{equation}
\begin{split}
I_{BI}=sign(\overline{\zeta}_{xr})\cdot (\partial_z([ (\partial_x B'_y)u'_x]_{x})+\partial_z([ (\partial_y B'_y)u'_y]_{x})+\partial_z([(\partial_z B'_y)u'_z]_x)\\-\partial_y([(\partial_x B'_z)u'_x]_x-[(\partial_x B'_z)u'_x]_{x,z})-\partial_y([(\partial_y B'_z)u'_y]_x-[(\partial_y B'_z)u'_y]_{x,z})\\-\partial_y([(\partial_z B'_z)u'_z]_x-[(\partial_z B'_z)u'_z]_{x,z}))
\end{split}
\end{equation}
\begin{equation}
I_{BJ}= sign(\overline{\zeta}_{xr}) \cdot (\frac{1}{Re_m}\Delta_1 \overline{\zeta}_{xr})
\end{equation}

These components of roll current density forcing are identified as the current density in the $x$ direction induced by mean tilting and stretching, ($I_{BF}$), fluctuation tilting and stretching, ($I_{BG}$),  mean advection, $(I_{BH})$, fluctuation advection, $(I_{BI})$, and dissipation, $(I_{BJ})$.

\begin{figure}
\centering\includegraphics[width=\linewidth]{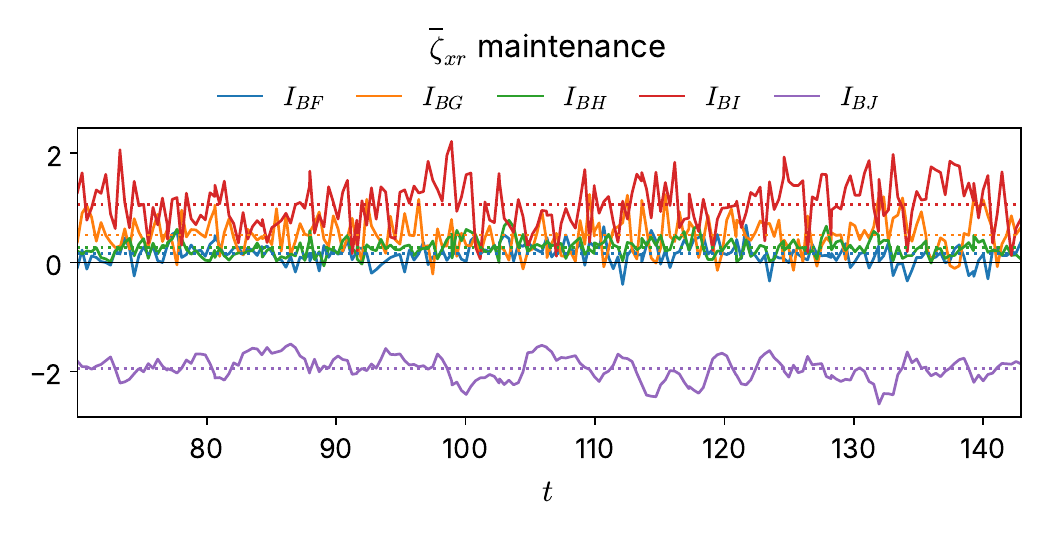}
\caption{Equilibrium balance for the roll current density, $\overline{\zeta}_{xr}$, maintenance in self-sustaining DNS turbulence showing mean tilting and stretching, $I_{BF}(y,z,t)$, fluctuation tilting and stretching, $I_{BG}(y,z,t)$, mean advection, $I_{BH}(y,z,t)$, fluctuation advection, $I_{BI}(y,z,t)$, and dissipation, $I_{BJ}(y,z,t)$, averaged in $y$ and $z$. The dominant balance is positive contributions from fluctuation tilting and stretching and from fluctuation advection balancing the negative contribution from dissipation. $Re=Re_m=400$, $L_x=3.5\pi$, $L_y=2$, $L_z=3.6\pi$.}
\label{fig:maint_zeta}
\end{figure}

Time series of the spatially averaged diagnostics, $I_{BF}$--$I_{BJ}$, shown in figure~\ref{fig:maint_zeta}, reveal
that the dominant balance maintaining the roll current density is between the positive contributions from fluctuation
tilting and stretching, $I_{BG}$, and fluctuation advection, $I_{BI}$, and the negative contribution from dissipation,
$I_{BJ}$. The cross correlations between the fluctuation velocity and magnetic field are systematically organized so
that their electromotive force drives the current density in the $x$ direction, maintaining the roll magnetic field
against dissipation. This is the same balance as that maintaining the roll current density in MHD Couette turbulence
\citep{Kim CouetteMHD}. The mean terms, mean tilting and stretching, $I_{BF}$, and mean advection, $I_{BH}$, also
contribute positively, but they are smaller than the fluctuation terms.

Summarizing, the streak velocity is maintained by lift-up and the Maxwell stress against the Coriolis force and
dissipation; the roll vorticity is sustained jointly by the Coriolis force and the Maxwell- and Reynolds-stress against dissipation;
the streak magnetic field is maintained by tilting by the background shear against fluctuation tilting, fluctuation advection and
dissipation; and the roll current density is maintained by fluctuation tilting and stretching and fluctuation advection against
dissipation.

We emphasize that the magnetic field component of the RSS whose maintenance was analyzed above was not imposed, but
was instead created by the feedback regulation mechanism of the SSD. The SSD instability produces both the streak magnetic field and the
roll magnetic field (section~\ref{compositeinstabilityresultssection}), and in the self-sustaining state these mean
magnetic field components are maintained by the interaction between the first and second cumulants, as discussed in
this section. This self-generated mean field is an essential component of the SSP:
the turbulence does not self-sustain when this self-generated mean field is removed.\footnote{We have verified that removing the self-generated magnetic field, the streak magnetic field, $\overline{B}_{xs}$, results in laminarization of the self-sustaining Keplerian turbulence.} %

Sections~\ref{sec:maint} and \ref{sec:maintB} have examined how the components of the RSS carried by the mean
velocity field, $\overline{\bv{u}}$, and the mean magnetic field, $\overline{\bv{B}}$, are maintained. We now turn to
the fluctuations themselves, contained in the covariance, and examine how their kinetic and magnetic energies are
sustained.

\section{Maintenancce of the fluctuation turbulent kinetic and magnetic
energies}
\label{sec:energetics}
In MHD Couette turbulence, the fluctuations are maintained by downgradient transport from the streak velocity and streak magnetic
field \citep{Kim CouetteMHD}. In MHD Keplerian turbulence, the Coriolis force acts to redistribute the streak
generated by lift-up into the roll, and its amplitude is $4/3$ that of lift-up. As shown in section~\ref{sec:maint}, the
streak velocity is consequently maintained by upgradient transport by the Maxwell stress ($I_F>0$). Therefore, this means
fluctuations do not maintain themselves by the same mechanism as in MHD Couette turbulence. While the streak magnetic field is still drawn down downgradient
by the fluctuations through fluctuation tilting and advection ($I_{BB},I_{BD}<0$), this raises the question of whether
the fluctuations are sustained solely by transport from the streak magnetic field.

To answer this question and to understand how fluctuations are sustained,  we form the budgets of TKE \eqref{eq:tke_def} and TME \eqref{eq:tme_def}. The equations for
TKE and TME are written as
\begin{align}
\frac{d\,\mathrm{TKE}}{dt} &= P^K_{\overline{\bv{u}}} + P^K_{\overline{\bv{B}}} + T_{\overline{\bv{B}}} + X - D_K \nonumber\\
 &= P^K_S + P^K_{\overline{u}_{xs}} + P^K_{\overline{u}_\perp} + P^K_{\overline{B}_{xs}} + P^K_{\overline{B}_\perp}
 + T_{\overline{\bv{B}}} + X - D_K,
\label{eq:tke}\\
\frac{d\,\mathrm{TME}}{dt} &= P^M_{\overline{\bv{u}}} + P^M_{\overline{\bv{B}}} - T_{\overline{\bv{B}}} - X - D_M \nonumber\\
 &= P^M_S + P^M_{\overline{u}_{xs}} + P^M_{\overline{u}_\perp} + P^M_{\overline{B}_{xs}} + P^M_{\overline{B}_\perp}
 - T_{\overline{\bv{B}}} - X - D_M.
\label{eq:tme}
\end{align}
the terms are production (or sink, if negative) from the mean flow,
\begin{equation}
P^K_{\overline{\bv{u}}}=-[\bv{u}'\cdot(\bv{u}'\cdot\nabla)\overline{\bv{u}}]_{x,y,z},\qquad
P^M_{\overline{\bv{u}}}=[\bv{B}'\cdot(\bv{B}'\cdot\nabla)\overline{\bv{u}}]_{x,y,z},
\end{equation}
which can be decomposed into production from the background shear, from the streak velocity and from the roll velocity.
Here the streamwise mean velocity is written as its spanwise average, $[\overline{u}_x]_z(y)$, which contains the
Keplerian shear together with its spanwise-averaged modification, reflected in the zonal flows shown in
section~\ref{sec:zonal}, and which we refer to as the background shear, plus
the streak velocity, $\overline{u}_{xs}=\overline{u}_x-[\overline{u}_x]_z$, with the roll velocity
$\overline{\bv{u}}_\perp=(\overline{u}_y,\overline{u}_z)$:
\begin{align}
P^K_{\overline{\bv{u}}} &= \underbrace{-\Big[u'_xu'_y\frac{d[\overline{u}_x]_z}{dy}\Big]_{x,y,z}}_{P^K_S}
\;\underbrace{-\,[u'_x(\bv{u}'\cdot\nabla)\overline{u}_{xs}]_{x,y,z}}_{P^K_{\overline{u}_{xs}}}
\;\underbrace{-\,[\bv{u}'\cdot(\bv{u}'\cdot\nabla)\overline{\bv{u}}_\perp]_{x,y,z}}_{P^K_{\overline{u}_\perp}},
\label{eq:PKu}\\
P^M_{\overline{\bv{u}}} &= \underbrace{\Big[B'_xB'_y\frac{d[\overline{u}_x]_z}{dy}\Big]_{x,y,z}}_{P^M_S}
\;+\;\underbrace{[B'_x(\bv{B}'\cdot\nabla)\overline{u}_{xs}]_{x,y,z}}_{P^M_{\overline{u}_{xs}}}
\;+\;\underbrace{[\bv{B}'\cdot(\bv{B}'\cdot\nabla)\overline{\bv{u}}_\perp]_{x,y,z}}_{P^M_{\overline{u}_\perp}},
\label{eq:PMu}
\end{align}
Production (or sink, if negative) from the mean magnetic field,
\begin{equation}
P^K_{\overline{\bv{B}}}=[\bv{u}'\cdot(\bv{B}'\cdot\nabla)\overline{\bv{B}}]_{x,y,z},\qquad
P^M_{\overline{\bv{B}}}=-[\bv{B}'\cdot(\bv{u}'\cdot\nabla)\overline{\bv{B}}]_{x,y,z},
\end{equation}
can likewise be decomposed into production from the streak magnetic field, $\overline{B}_{xs}$, and from the roll magnetic field,
$\overline{\bv{B}}_\perp=(\overline{B}_y,\overline{B}_z)$:
\begin{align}
P^K_{\overline{\bv{B}}} &= \underbrace{[u'_x(\bv{B}'\cdot\nabla)\overline{B}_{xs}]_{x,y,z}}_{P^K_{\overline{B}_{xs}}}
\;+\;\underbrace{[\bv{u}'\cdot(\bv{B}'\cdot\nabla)\overline{\bv{B}}_\perp]_{x,y,z}}_{P^K_{\overline{B}_\perp}},
\label{eq:PKB}\\
P^M_{\overline{\bv{B}}} &= \underbrace{-\,[B'_x(\bv{u}'\cdot\nabla)\overline{B}_{xs}]_{x,y,z}}_{P^M_{\overline{B}_{xs}}}
\;\underbrace{-\,[\bv{B}'\cdot(\bv{u}'\cdot\nabla)\overline{\bv{B}}_\perp]_{x,y,z}}_{P^M_{\overline{B}_\perp}}.
\label{eq:PMB}
\end{align}
The remaining terms are the exchange
\begin{equation}
T_{\overline{\bv{B}}}=[\bv{u}'\cdot(\overline{\bv{B}}\cdot\nabla)\bv{B}']_{x,y,z}=-[\bv{B}'\cdot(\overline{\bv{B}}\cdot\nabla)\bv{u}']_{x,y,z}
\end{equation}
by bending of the fluctuation field lines by the mean field, which creates no fluctuation energy but moves it between
TME and TKE; the corresponding exchange by fluctuation--fluctuation interactions,
\begin{equation}
X=[\bv{u}'\cdot(\bv{B}'\cdot\nabla)\bv{B}']_{x,y,z}=-[\bv{B}'\cdot(\bv{B}'\cdot\nabla)\bv{u}']_{x,y,z},
\label{eq:X}
\end{equation}
which is present in the DNS but not in SSD; and dissipation,
\begin{equation}
D_K=\frac{1}{Re}[|\nabla\bv{u}'|^2]_{x,y,z},\qquad D_M=\frac{1}{Re_m}[|\nabla\bv{B}'|^2]_{x,y,z}.
\label{eq:diss}
\end{equation}

\begin{figure}
\centering
\includegraphics[width=\linewidth]{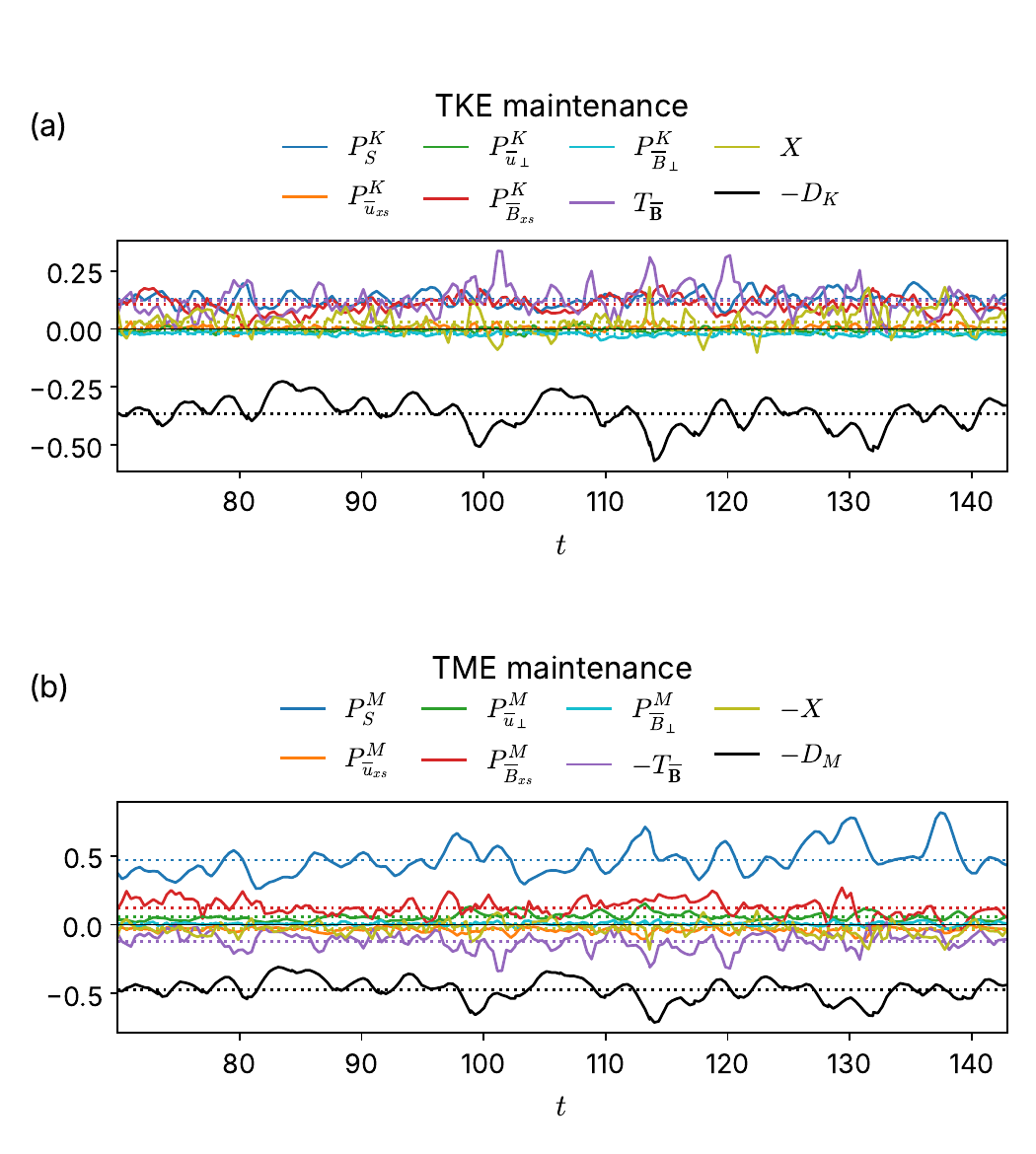}
\caption{Maintenance of (a) TKE \eqref{eq:tke} and (b) TME \eqref{eq:tme} in self-sustaining DNS turbulence. Shown are (a) TKE production from the background shear, $P^K_S$, the streak velocity, $P^K_{\overline{u}_{xs}}$, the roll velocity, $P^K_{\overline{u}_\perp}$, the streak magnetic field, $P^K_{\overline{B}_{xs}}$, and the roll magnetic field, $P^K_{\overline{B}_\perp}$, the bending term, $T_{\overline{\bv{B}}}$, the fluctuation--fluctuation exchange, $X$, and dissipation, $-D_K$; and (b) TME production from the background shear, $P^M_S$, the streak velocity, $P^M_{\overline{u}_{xs}}$, the roll velocity, $P^M_{\overline{u}_\perp}$, the streak magnetic field, $P^M_{\overline{B}_{xs}}$, and the roll magnetic field, $P^M_{\overline{B}_\perp}$, the bending term, $-T_{\overline{\bv{B}}}$, the fluctuation--fluctuation exchange, $-X$, and dissipation, $-D_M$. $Re=Re_m=400$, $L_x=3.5\pi$, $L_y=2$, $L_z=3.6\pi$.}
\label{fig:energetics}
\end{figure}

Time series of the TKE and TME budgets in self-sustaining DNS turbulence are shown in
figure~\ref{fig:energetics}. The principal terms in the TKE budget are
positive contributions from production from the background shear, $P^K_S$, production from the streak magnetic field,
$P^K_{\overline{B}_{xs}}$, and the exchange $T_{\overline{\bv{B}}}$ (TME$\to$TKE), opposed by the negative contribution from
dissipation, $-D_K$. Similarly, the principal terms in the TME budget are positive contributions from production
from the background shear, $P^M_S$, from the roll velocity, $P^M_{\overline{u}_\perp}$, and from the streak magnetic field,
$P^M_{\overline{B}_{xs}}$, opposed by negative contributions from $P^M_{\overline{u}_{xs}}$, through which the fluctuations provide
up-gradient transport to the streak velocity, from the exchange, $-T_{\overline{\bv{B}}}$ (TME$\to$TKE), and from
dissipation, $-D_M$.

The fluctuation energy maintenance diagnostics shown in figure~\ref{fig:energetics} reveal that the fluctuation energy is
maintained primarily by extracting energy from the streak magnetic field and the roll velocity, while providing energy  to the
streak velocity. The mean magnetic field component of the RSS converts part of the fluctuation TME into TKE through
$T_{\overline{\bv{B}}}$. 
The fluctuations are maintained at statistical equilibrium by the feedback regulated
parametric neutrality of the time-dependent composite RSS, which is in turn maintained at finite amplitude by the Reynolds and Maxwell stresses and
the electromotive force of the fluctuations (sections~\ref{sec:maint} and \ref{sec:maintB}), also under feedback regulation. Together these interactions
constitute the feedback regulated self-sustaining process supporting the turbulent state.

\section{Discussion and Conclusion}
The hydrodynamic equations of Keplerian flow formulated as a perturbation stability problem about a laminar equilibrium state do not support instability. In the absence of an imposed background magnetic field, the MHD equations of Keplerian flow similarly formulated as a perturbation stability problem  do not support an instability. Although angular momentum transport in accretion disks is central to disk dynamics, lacking an instability, the mechanism underlying this transport remains a subject of controversy. The key to identifying the mechanism lies in discovering the underlying instability by analyzing the turbulence dynamics using an SSD formulation of the MHD equation in which the instability is found in the state space of cumulants rather than in the primitive variables. In the S3T SSD closed at second order the second cumulant, which is the ensemble mean covariance of the state fluctuations, is treated as a linear variable in the perturbation analysis, although it is quadratically nonlinear as a primitive variable. This allows the full power of linear perturbation analysis to be brought to bear on the nonlinear instability underlying the turbulence.

In this work we found that, in the presence of a small amplitude background turbulence in a conducting Keplerian flow, SSD instabilities arise from the cooperative interaction between the first and second cumulants.  In these channel solutions unstable modes emerge with remarkably similar structure in the velocity field and the magnetic field characterized primarily by a $90^0$ phase shift in $z$ between them similar to that previously seen in the MHD Couette dynamo and also in channel MRI solutions. 
Because the SSD we use is the MHD equations closed at second order, it contains the nonlinear mechanism responsible for establishing finite amplitude equilibrium states, both for fixed points and, in the case of turbulent RSS states, the statistical mean state. We identified equilibrium channel solutions corresponding to both fixed-point and turbulent regimes, 
which allowed us to study in detail the physical mechanisms underlying their dynamics.

Once the transition to the turbulent state occurs, the excitation supporting the instability that produced the transition can be removed, and the turbulence subsequently self-sustains, in
both the SSD and DNS (section~\ref{sec:ssp}). Self-sustaining MHD Keplerian turbulence in the absence of an imposed
field, and hence without the MRI, had been previously simulated \citep{Rincon-Ogilvie-Proctor-2007, Riols-etal-2013}. In this work we identified the self-sustaining mechanism to be cooperative interaction
between the first and second cumulants of the SSD formulation. Using maintenance diagnostics, we analyzed in detail this mechanism sustaining Keplerian turbulence.

The SSP identified here in Keplerian flow exhibits some characteristics distinct from the SSP operating in Couette flow. Unlike in MHD Couette turbulence, the
Coriolis force is a strong stabilizer of the streak velocity: lift-up by the Keplerian shear, $q\Omega=\tfrac32\Omega$, is
only $3/4$ of the Coriolis term, $2\Omega$. Maintenance of streak therefore requires additional positive forcing. Here, that additional positive forcing is provided through
the Maxwell stress of the fluctuations, while the Coriolis force, together with the Reynolds and Maxwell stress torques,
maintains the roll vorticity. The streak magnetic field is maintained by tilting of the roll magnetic field by the
background shear and is opposed by the fluctuations, and the roll current density is maintained by
fluctuation tilting and stretching and fluctuation advection, as in MHD Couette turbulence. Consequently, whereas in MHD
Couette turbulence the fluctuations are held at parametric neutrality by extracting energy from both the velocity and
the magnetic streaks, in Keplerian turbulence they are held at parametric neutrality by drawing their energy from the background shear, the streak magnetic field, $\overline{B}_{xs}$, and the roll velocity $(\overline{u}_y,\overline{u}_z)$, while providing upgradient transport to streak velocity, $\overline{u}_{xs}$, through Maxwell stress.

Notably, the RMS fluctuation field required for S3T channel solution instability is only $7\%$ of the poloidal field strength required for the MRI at our Reynolds number. This result implies that the SSD mechanism identified here, which self-sustains once transition to turbulence occurs, is a highly effective transport mechanism.

\end{document}